\documentclass{IEEEtran}
\usepackage{cite}
\usepackage{amsmath,amssymb,amsfonts}
\usepackage{algorithmic}
\usepackage{graphicx}
\usepackage{textcomp}
\usepackage[table]{xcolor} 
\usepackage{subfigure}
\usepackage{placeins} 
\usepackage{bm}
\usepackage{afterpage} 
\usepackage{enumerate}
\def\BibTeX{{\rm B\kern-.05em{\sc i\kern-.025em b}\kern-.08em
    T\kern-.1667em\lower.7ex\hbox{E}\kern-.125emX}}
\begin{document}
\title{
Digital Twin Channel-Driven AI for Radio Environment Emulation in 6G Wireless Testing}
\author{
Heng Wang, \IEEEmembership{Member, IEEE}, Zhenyun Hu, Jianhua Zhang, \IEEEmembership{Fellow, IEEE}, Yuxiang Zhang, \IEEEmembership{Member, IEEE}, \\  Li Yu, Changsheng Zhao, Zhangfeng Ma, \IEEEmembership{Member, IEEE}, Xiaohang Yang, and Xiang Zhang

\thanks{ Heng Wang, Zhenyun Hu, Yuxiang Zhang, Li Yu, Changsheng Zhao and Jianhua Zhang are with the State Key Laboratory of Networking and Switching Technology, Beijing University of Posts and Telecommunications, Beijing 100876, China (e-mail: hengwang@bupt.edu.cn; huzhenyun@bupt.edu.cn; zhangyx@bupt.edu.cn; li.yu@bupt.edu.cn; zhaochangsheng@bupt.edu.cn; jhzhang@bupt.edu.cn). }

\thanks{Zhangfeng Ma is with the School of Information Science and Engineering, Shaoyang University, Shaoyang 422000, China (e-mail:zhangfeng.ma@vip.126.com).}

\thanks{Xiaohang Yang and Xiang Zhang are with China Academy of Information and Telecommunications Technology (CAICT), Beijing 100191, China (e-mail:  yangxiaohang@caict.ac.cn; zhangxiangl@caict.ac.cn).}
}
\maketitle

\begin{abstract}
High-fidelity three-dimensional (3-D) channel emulation is essential for sixth-generation (6G) over-the-air (OTA) testing, where flexible probe deployment in multi-probe anechoic chamber (MPAC) systems plays a critical role. However, existing probe optimization methods often suffer from either high computational complexity or insufficient emulation accuracy, making them unsuitable for dynamic channel emulation scenarios. To address this issue, this paper proposes a novel digital twin channel (DTC)-based data–model dual-driven probe location optimization framework for MPAC systems. First, the probe weighting problem is reformulated into a standard quadratic programming (QP) form, enabling efficient optimization while maintaining identical accuracy to conventional convex optimization approaches. Then, a multi-domain Artificial Intelligence (AI) architecture is developed to jointly exploit multipath spatial features, spatial correlation, and spatial field responses for propagation-aware channel representation learning. A differentiable QP module is further integrated into an end-to-end unsupervised framework for physical emulation optimization. Numerical results demonstrate that the proposed method achieves both higher emulation accuracy and significantly improved computational efficiency, reducing the optimization runtime from hour-level iterative optimization to second-level inference. Furthermore, the proposed network exhibits strong generalization capability across unseen frequency points and different probe configurations. Experimental validation based on a programmable amplitude and phase control network (PAPCN)-enabled virtual MPAC setup further confirms that the proposed method achieves high-fidelity 3-D channel emulation, with the maximum spatial correlation deviation remaining below 0.12 even under challenging channel conditions, whereas the conventional method exhibits deviations up to 0.28.
\end{abstract}

\section{Introduction}

\IEEEPARstart{T}{he} development of the sixth-generation (6G) wireless systems is undergoing rapid advancement. The Third Generation Partnership Project (3GPP) has recently specified the core use cases and service requirements for 6G \cite{870}, while the International Telecommunication Union (ITU) has also outlined the minimum technical performance for 6G, introducing substantially elevated key performance indicators (KPIs) compared to previous generations\cite{ITU_IMT}. Reliable radio testing is essential to verify whether wireless devices perform as intended in real-world environments. It helps manufacturers identify potential flaws in the research and development period to ensure the required KPIs.

Field trials in open live networks are typically time-consuming and cost-intensive, while also exhibiting limited reproducibility due to dynamic and uncontrollable propagation environments. Therefore, it is preferable to emulate realistic wireless channels in a laboratory environment for the device under test (DUT). Conductive testing has been widely adopted due to its simplicity and low cost. In this method, the test signals, after being convolved with the target channel response emulated in a channel emulator (CE), are directly fed to the DUT via coaxial cables, bypassing the built-in antennas \cite{fan2018over}. However, as 6G terminals become highly integrated, there are no accessible cable interfaces for testing purposes, rendering conductive testing impractical. To address this issue, the testing methodology inevitably shifted to over-the-air (OTA) testing, i.e., reproducing the target channel environment for the DUT in a radiated manner\cite{wang2025achieving}\cite{wang2025novel}\cite{fan2013emulating}\cite{fan2014channel}\cite{kyosti2018radiated}\cite{gao2022over}.

The multi-probe anechoic chamber (MPAC) is a typical field emulation-based OTA testing method, which can physically reconstruct a realistic propagation environment for the DUT in an anechoic chamber. Specifically, with multiple probe antennas deployed around the test zone, the target spatial channel profile is synthesized by appropriately adjusting the probe power weights \cite{kyosti2012channel}.  Meanwhile, other channel properties, such as temporal and frequency characteristics, can be easily emulated by the CE. The MPAC method has already been standardized by 3GPP for fifth-generation (5G) New Radio (NR) terminal performance testing \cite{3GPP827}\cite{3GPP551}. However, despite its commercial utilization for 5G, the current MPAC setup suffers from significant limitations for 6G OTA testing. As outlined in \cite{3GPP827}, only a limited number of predefined static channel models are specified for radio testing. For example, the two-dimensional (2-D) Urban Micro (UMi) CDL-A and Urban Macro (UMa) CDL-C models for sub-6 GHz terminals are defined, which are inadequate for 6G testing requirements. This limitation arises from the trend that 6G wireless devices are becoming increasingly intelligent and are expected to proactively adapt to diverse and dynamic channel environments \cite{zemen2024site}. Consequently, the capability to emulate arbitrary dynamic channel environments with high fidelity is essential for comprehensive radio performance evaluation. As demonstrated in \cite{ji2018channel}\cite{fan2013emulating}\cite{fan2014probe}, spatial emulation accuracy is largely determined by how well the probe layout is adapted to the target channel. However, current MPAC systems typically employ fixed probe layout strategies, which are insufficient to accurately emulate arbitrary spatial channel profiles. Furthermore, 6G terminals are expected to be equipped with more antennas\cite{meng2024sub}\cite{xia2024millimeter}, and three-dimensional (3-D) channel emulation is required even for sub-6 GHz terminals, thereby imposing more demanding requirements on spatial emulation capability. On the other hand, computational complexity emerges as another key technical challenge for dynamic channel emulation \cite{kyosti2018emulating}, yet it is typically neglected in 5G static channel emulation.

Flexible probe deployment is an effective strategy for achieving high-fidelity spatial emulation. Specifically, probe antennas can be repositioned to optimize spatial locations according to the target channel characteristics, thereby significantly improving emulation accuracy, as demonstrated in \cite{fan2014channel}. \textcolor{black}{Such flexibility can be realized through different hardware configurations. In a physically reconfigurable MPAC system, probe antennas can be mechanically repositioned over the chamber surface according to the target channel characteristics \cite{fan2014channel}\cite{gao2022over}. Alternatively, in a virtual MPAC setup, a programmable phase-matrix network can electronically synthesize the propagation responses corresponding to arbitrary probe locations, enabling flexible probe configurations without physically moving the antennas \cite{wang2022efficient}\cite{kyosti2020fading}\cite{reed2018massive}.} To date, various probe location optimization methods have been proposed \cite{fan2014probe}\cite{kyosti2018emulating}\cite{fan2014channel}\cite{wang2019plane}\cite{jiang2024time}\cite{jiang2021time}\cite{wang2022efficient}\cite{chen2023dynamic}, which can be generally categorized into three types: population-based optimization methods, sequential selection methods, and channel mapping methods. Population-based optimization algorithms initialize multiple candidate solutions and iteratively explore the solution space. Representative methods include genetic algorithms (GA) \cite{fan2014channel} and particle swarm optimization (PSO) \cite{wang2019plane}. While effective for accurate channel emulation, these methods suffer from high computational complexity and slow convergence. In particular, for high-dimensional probe optimization problems, they are prone to being trapped in local optima. In sequential selection methods, the 3-D spatial search space is first discretized into a large number of candidate probe locations. At each iteration, the contribution of each candidate location to spatial channel emulation is evaluated, and the probe location with the highest contribution is selected. This process is repeated until the required number of probes is obtained. The representative methods include the orthogonal matching pursuit (OMP) method \cite{wang2020probe} and the multi-shot method \cite{fan2014probe}. While with reduced computational complexity compared to the population-based algorithms, the sequential selection methods are still inadequate for dynamic channel emulation. Furthermore, these methods rely on local decisions and may lead to suboptimal solutions. Channel mapping methods, represented by the spatial angle mapping (SAM) method proposed in \cite{kyosti2018radiated}, offer an efficient alternative for probe placement. Specifically, the spatial positions exhibiting the highest power in the channel power angular spectrum (PAS) are directly selected as probe locations. However, since this approach overlooks the overall spatial profile, the emulation accuracy is typically compromised.

In addition to probe deployment, the strategy for computing probe power weights is also critical for both the accuracy and efficiency of channel emulation. Reference \cite{fan2013emulating} first applied convex optimization to compute the power weights, yielding the optimal solution. However, this numerical optimization suffers from high computational complexity in dynamic channel emulation \cite{kyosti2018emulating}\cite{wang2022efficient}. While two efficient probe weighting methods based on PAS sampling were proposed in \cite{kyosti2018emulating} and \cite{kyosti2018radiated}, their emulation accuracy degrades significantly compared to the optimal solution. Later, novel closed-form weighting methods offering optimal accuracy were proposed in \cite{wang2022efficient} and \cite{chen2023dynamic}. However, they do not incorporate nonlinear constraints into the calculations, which may require multiple iterations to satisfy constraints in certain cases. To address this issue, reference \cite{li2023efficient} exploits the Douglas-Rachford splitting method to obtain the optimal solution efficiently, yet two hyperparameters are introduced.

Recently, the concept of the digital twin channel (DTC) was introduced in \cite{wang2024digital}. Through the creation of a comprehensive digital replica of multi-domain channel characteristics to train artificial intelligence (AI) models, this new paradigm can significantly enhance physical layer performance\cite{zhang2025wireless}\cite{wang2025radio}\cite{yu2024channelgpt}\cite{wang2024electromagnetic}\cite{cai2026paradigm}\cite{liu2020vision}. Motivated by this, we employ the DTC framework to address the probe optimization problem. \textcolor{black}{Compared with conventional probe optimization algorithms that primarily rely on numerical search, the proposed method incorporates physical channel characteristics into the probe optimization process, achieving higher-fidelity 3-D channel emulation with improved computational efficiency for 6G OTA testing.} The main contributions of this paper are summarized as follows:

\begin{itemize}
  \item 
We reformulate the probe weighting problem into a standard Quadratic Programming (QP) form, which can be efficiently solved by dedicated QP solvers. This formulation eliminates the severe canonicalization overhead inherent in general-purpose convex optimization solvers (e.g., CVX) \cite{fan2013emulating}, significantly reducing computational complexity without compromising accuracy. More importantly, compared to traditional probe weighting strategies, the proposed method can be directly embedded into AI model training, since it supports exact gradient backpropagation without additional algorithm unrolling \cite{amos2017optnet}.

\end{itemize}

\begin{itemize}
  \item 
A data-model dual-driven AI architecture, utilizing multi-domain spatial channel representations as input, is designed to deduce the optimal probe layout. Specifically, the raw multipath data characterize the intrinsic spatial channel topology. Meanwhile, the spatial correlation and field response of the target channel within the test zone serve as task-oriented observation features that capture the electrical size-dependent spatial characteristics. This model can effectively learn the underlying physical mapping mechanisms, yielding strong generalization capabilities and maintaining robust performance even in unseen frequency bands. Furthermore, a differentiable optimization module is integrated, enabling an end-to-end unsupervised training that directly minimizes the physical emulation error rather than relying on pure data-fitting \cite{amos2017optnet}.
\end{itemize}

\begin{itemize}
  \item 
The channel emulation performance of the deduced probe layout was validated via experimental measurements. \textcolor{black}{A stand-alone programmable amplitude and phase control network (PAPCN) is employed to emulate the propagation responses corresponding to the optimized probe locations for hardware-level validation \cite{kyosti2020fading}.} Even for the extreme channel case, i.e., with a large number of clusters and large angular spreads, good emulation accuracy can be obtained, demonstrating the effectiveness of the proposed AI model for high-fidelity 3-D channel emulation.

\end{itemize}

The remainder of this paper is organized as follows. Section ${\rm{\uppercase\expandafter{\romannumeral2}}}$ outlines the MPAC-based system model for channel emulation. Section ${\rm{\uppercase\expandafter{\romannumeral3}}}$ derives a novel probe weighting strategy based on a QP formulation. Section ${\rm{\uppercase\expandafter{\romannumeral4}}}$ presents the proposed DTC-based data–model dual-driven AI architecture for probe location optimization. Numerical results are presented in Section ${\rm{\uppercase\expandafter{\romannumeral5}}}$, followed by experimental results in Section ${\rm{\uppercase\expandafter{\romannumeral6}}}$. Finally, conclusions are drawn in Section ${\rm{\uppercase\expandafter{\romannumeral7}}}$.

\begin{figure}[t]
\includegraphics[height=3.5cm]{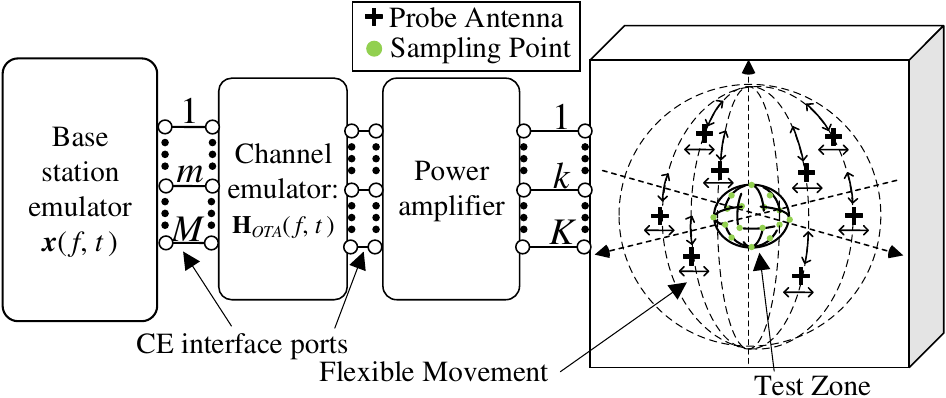}
\centering
\setlength{\abovecaptionskip}{-0.0cm}   
\caption{ The schematic diagram of the flexible MPAC setup.}
\label{MPAC}
\end{figure}

\section{System Model}

Fig. \ref{MPAC} illustrates the system diagram of the flexible MPAC setup, comprising a base station (BS) emulator, a CE, a power amplifier box, and a number of movable probes located in an anechoic chamber. For the downlink, the test signal $\boldsymbol{x}(f,t)$ is generated in the BS emulator and then sent to the CE. $f$ and $t$ denote the frequency and time, respectively. The test signal is further processed by the channel responses $\mathbf{H}_{OTA}(f,t)$ in the CE, which reflect all target channel characteristics except those in the spatial domain. Subsequently, the resulting independent and identically distributed (i.i.d.) signals from the CE are amplified and fed to the $K$ movable probes, whose spatial positions are optimized according to the target channel model. The probes radiate signals with optimized power weights, thereby synthesizing the target channel spatial profiles on the DUT side within the test zone. The key to channel emulation is to optimize the probe locations and power weights for high-fidelity channel spatial profile emulation. In the following, the target channel model, i.e., the geometry-based stochastic channel (GBSC) model, and the spatial channel emulation framework are introduced.
\subsection{Target Channel Model}

The GBSC model is widely adopted to characterize the propagation channel with a good balance between model accuracy and complexity \cite{zhang2025unified}\cite{miao2025far}\cite{miao2023sub}. As outlined in \cite{zhang2023channel}, the channel model consists of multiple clusters, each corresponding to a collection of propagation paths characterized by specific channel parameters. For a MIMO downlink system with $S$ antennas at the transmitter (Tx) side and $U$ antennas at the receiver (Rx) side, the channel transfer function can be modeled as \cite{zhang2023channel}: 
\begin{equation}
  \begin{aligned}
h_{u,s}(t, f) = \sum_{n=1}^N h_{u,s,n}(t, f),
\end{aligned}
\end{equation}
where $N$ is the number of clusters. For simplicity, without loss of generality, only the single polarization of the channel is considered here, and the channel transfer function of the $n$-th cluster can be expressed as:
\begin{equation}
  \begin{aligned}
h_{u,s,n}(t, f) &= \sqrt{\frac{P_n}{M}} \sum_{m=1}^M F_u^{Rx} (\varphi_{n,m}^{AoA}) \cdot F_s^{Tx} (\varphi_{n,m}^{AoD})\\
&\cdot \exp \left( j \frac{2\pi}{\lambda} \bm{\varphi}_{n,m}^{AoA}\cdot{\boldsymbol{r}}_u^{{Rx}} \right) \cdot \exp \left( j \frac{2\pi}{\lambda} \bm{\varphi}_{n,m}^{AoD}\cdot \boldsymbol{r}_s^{{Tx}} \right)\\&
\cdot \exp(j 2\pi \vartheta_{n,m} t + j \psi_{n,m}) \cdot \exp(-j 2\pi f\tau_n)
\end{aligned}
\end{equation}
where ${P_n}$ and $\tau_n$ represent the power and delay of the $n$-th cluster. $M$ is the number of paths within each cluster, and $M = 20$ is typically adopted. All parameters indexed by $m$ and $n$ correspond to the $m$-th path of the $n$-th cluster. $\varphi_{n,m}^{AoA}$ and $\varphi_{n,m}^{AoD}$ denote the solid angle of arrival (AoA) and solid angle of departure (AoD), respectively. $\bm{\varphi}_{n,m}^{AoA}$ and $\bm{\varphi}_{n,m}^{AoD}$ are the corresponding unit direction vectors. $\vartheta_{n,m}$ and $\psi_{n,m}$ denote the Doppler frequency and random initial phase, respectively. In addition, $\boldsymbol{r}_u^{{Rx}}$ and $\boldsymbol{r}_s^{{Tx}}$ are the spatial location vectors of the $u$-th Rx antenna and the $s$-th Tx antenna, respectively, with $F_u^{Rx}$ and $F_s^{Tx}$ being the corresponding antenna patterns. 
\subsubsection{Spatial Correlation}
The spatial correlation, which measures the similarity between different antennas, can be used to characterize the spatial properties of a MIMO channel.  \textcolor{black}{Assuming isotropic antenna patterns}, the spatial correlation of the $n$-th cluster of the target channel for an arbitrary RX antenna pair $(u_1,u_2)$ can be calculated as \cite{ji2018channel}:
\begin{equation}
  \begin{aligned}
\rho^n_{{u}_1, {u}_2} &= \frac{1}{\beta_0} \cdot {\rm{E}} \{ h_{{u}_1, s, n}(t, f) \cdot h_{{u}_2, s, n}(t, f)^* \}
\\&= \frac{1}{M} \sum_{m=1}^M \exp \left( j \frac{2\pi}{\lambda} \bm{\varphi}_{n,m}^{AoA}\cdot({\boldsymbol{r}}_{u_1}^{{Rx}}-\boldsymbol{r}_{u_2}^{{Rx}}) \right),
  \end{aligned}
\end{equation}
$\rm{E}(\cdot)$ and $(\cdot)^*$ represent the expectation and conjugate operators, respectively. $\beta_0$ is a normalization factor ensuring $\rho^n_{{u}_1, {u}_2} = 1$ when ${\boldsymbol{r}}_{u_1}^{{Rx}} =\boldsymbol{r}_{u_2}^{{Rx}}$. To characterize the spatial correlation of the target channel in the MPAC test zone, the test zone should be sampled with multiple spatial points as shown in Fig. \ref{MPAC}, which can be regarded as virtual antennas. \textcolor{black}{Note that the isotropic assumption allows the probe configuration to be optimized independently of the antenna patterns of a specific DUT. This does not imply that antenna pattern effects have been neglected. During OTA testing, the DUT receives the reconstructed channel through its own antennas, and the effects of its antenna patterns are naturally reflected in the received signals.}

\begin{figure}[t]
\includegraphics[height=5.5cm]{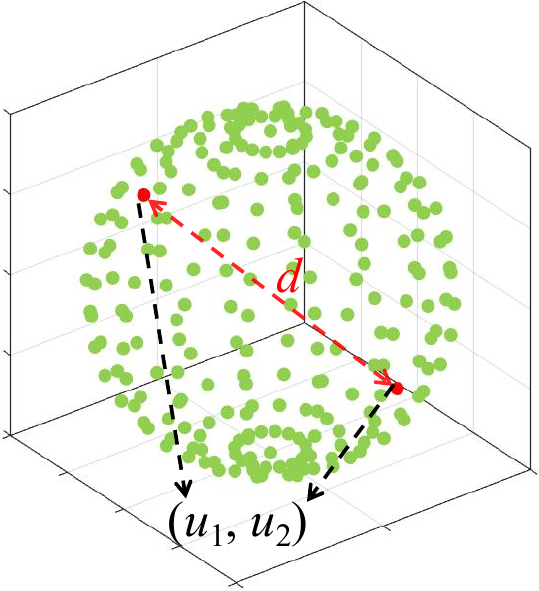}
\centering
\setlength{\abovecaptionskip}{-0.0cm}   
\caption{ The schematic diagram of the virtual antenna pairs.}
\label{sample}
\end{figure}

For a multi-cluster channel, the overall spatial correlation $\rho_{{u}_1, {u}_2}$ is given by the power-weighted sum of the per-cluster spatial correlations, owing to channel linearity:

\begin{equation}
  \begin{aligned}
\rho_{{u}_1, {u}_2} &= \frac{\sum_{n=1}^NP_n\cdot\rho^n_{{u}_1, {u}_2}}{\sum_{n=1}^NP_n}. 
  \end{aligned}
\end{equation}
By determining $L$ virtual antenna pairs over the test zone, a spatial correlation vector $\boldsymbol{\rho}\in\mathbb{C}^{L\times1}$ can be obtained. Various virtual antenna sampling methods have been discussed \cite{fan2013emulating}\cite{wang2017impact}\cite{zhang2019analysis}. The typical principle for determining virtual antenna pairs is illustrated in Fig. \ref{sample}, where virtual antenna $u_1$ is paired with $u_2$, which is symmetric with respect to the center of the spherical test zone. $d$ is the diameter of the test zone.

\subsubsection{Spatial Field Response} As indicated by (2) and (3), the spatial correlation is determined by the spatial field responses on the virtual antennas. Specifically, the field response of the $n$-th cluster at the $ u$-th virtual antenna can be expressed as: 
\begin{equation}
  \begin{aligned}
T^n_{{u}} =\frac{1}{M} \sum_{m=1}^M \exp \left( j \frac{2\pi}{\lambda} \bm{\varphi}_{n,m}^{AoA}\cdot{\boldsymbol{r}}_{u}^{{Rx}}\right).
  \end{aligned}
\end{equation}
Similarly, the spatial field response $T_{{u}}$ for a multi-cluster channel is given by the power-weighted sum of (5). Different from the second-order spatial correlation, it offers a direct physical-domain representation of the channel spatial profile at the test zone.



These two task-oriented representations, i.e., spatial correlation and field response, provide complementary perspectives on the channel spatial characteristics. They are essential for enabling the model to capture the underlying physical patterns. Their incorporation into the proposed model will be discussed in Section ${\rm{\uppercase\expandafter{\romannumeral4}}}$.

\subsection{Channel Emulation Model}
Similar to (3), the emulated second-order spatial correlation for an arbitrary virtual antenna pair $(u_1,u_2)$, using $K$ probes, can be expressed as \cite{fan2013emulating}:
\begin{equation}
  \begin{aligned}
\hat{\rho}_{{u}_1, {u}_2} 
= \sum_{k=1}^K g_k\cdot\exp \left( j \frac{2\pi}{\lambda} \bm{\Phi}_{k}\cdot({\boldsymbol{r}}_{u_1,l}^{{Rx}}-\boldsymbol{r}_{u_2,l}^{{Rx}}) \right),
  \end{aligned}
\end{equation}
where $\bm{\Phi}_{k}$ and $g_k$ are the unit direction
vector and real-valued power weight of the $k$-th probe. The subscript $l$ of $({\boldsymbol{r}}_{u_1,l}^{{Rx}}-\boldsymbol{r}_{u_2,l}^{{Rx}})$ corresponds to the $l$-th virtual antenna pair. For given probe locations, the optimization problem for probe power weights $\boldsymbol{g} = [g_1,\dots,g_K]^T \in \mathbb{R}^{K\times1}$ can be formulated as:
\begin{equation}
\begin{aligned}
&\boldsymbol{g} = \arg \min \| \boldsymbol{\hat{\rho}}(\boldsymbol{g}, {\boldsymbol\xi}) - \boldsymbol{{\rho}} \|_2^2,\\
& \text{s.t.} \quad g_k\geq0 \quad\text{and} \quad \|\boldsymbol{g} \|_1  =1.
\end{aligned}
\end{equation}
$\| \cdot \|_2$ and $\| \cdot \|_1$ are the 2-norm and 1-norm operators, respectively. $\hat{\boldsymbol{\rho}}\in\mathbb{C}^{L\times1}$ is the emulated spatial correlation vector for the same virtual antenna pairs as $ {\boldsymbol{\rho}}$. ${\boldsymbol\xi}  =\{\Phi_k\}\in\mathbb{R}^{K\times 1}$ is the vector containing the probe spatial angles. \textcolor{black}{ As indicated by (6), the emulated spatial correlation is jointly determined by the probe locations and power weights. Specifically, the $k$-th probe location determines its spatial direction and the corresponding spatial correlation response $\boldsymbol{a}_k=[\exp( j \frac{2\pi}{\lambda} \bm{\Phi}_{k}\cdot({\boldsymbol{r}}_{u_1,1}^{{Rx}}-\boldsymbol{r}_{u_2,1}^{{Rx}})),\cdots,\exp( j \frac{2\pi}{\lambda} \bm{\Phi}_{k}\cdot({\boldsymbol{r}}_{u_1,L}^{{Rx}}-\boldsymbol{r}_{u_2,L}^{{Rx}}))]^T\in\mathbb{C}^{L\times 1}$, while its power weight $g_k$ determines the relative contribution of that probe. The overall spatial correlation is obtained as the weighted sum of the individual probe responses.} As discussed earlier, the current fixed probe deployment strategy is insufficient for the arbitrary 3-D  channel emulation. Existing flexible deployment methods emphasize data fitting while overlooking the underlying physical patterns, resulting in either high computational complexity or limited accuracy. This motivates a novel data–model dual-driven AI architecture for flexible deployment optimization. On the other hand, although convex optimization can solve (7), its reliance on repeated parsing and canonicalization makes it inefficient for dynamic channel emulation \cite{amos2017optnet}. More importantly, it is not compatible with gradient backpropagation and thus cannot be directly incorporated into the AI learning framework \cite{amos2017optnet}.


\section{QP-Based Probe Weighting Method}
In this section, a more efficient method to solve (7) is proposed, without sacrificing accuracy. Specifically, the emulated spatial correlation vector can be expressed as \textcolor{black}{$\boldsymbol{\hat{\rho}} = {\rm{\bf{F}}(\boldsymbol\xi)}\cdot\boldsymbol{{g}}$, where ${\rm{\bf{F}}(\boldsymbol\xi)} = \left[\boldsymbol{a}_1,\boldsymbol{a}_2,...,\boldsymbol{a}_K  \right]\in\mathbb{C}^{L\times K}$}. Thus, (7) can be reformulated as:
\begin{equation}
\begin{aligned}
\| \boldsymbol{\hat{\rho}} - \boldsymbol{{\rho}} \|_2^2 &= \left\| \mathbf{F}\boldsymbol{g} - \boldsymbol{\rho} \right\|_2^2 \\&=  (\mathbf{F}\boldsymbol{g} - \boldsymbol{\rho})^H (\mathbf{F}\boldsymbol{g} - \boldsymbol{\rho})
\\&=(\mathbf{F}\boldsymbol{g})^H (\mathbf{F}\boldsymbol{g}) - (\mathbf{F}\boldsymbol{g})^H \boldsymbol{\rho} - \boldsymbol{\rho}^H (\mathbf{F}\boldsymbol{g}) + \boldsymbol{\rho}^H \boldsymbol{\rho}
\\&= \boldsymbol{g}^H \mathbf{F}^H \mathbf{F} \boldsymbol{g} - \boldsymbol{g}^H \mathbf{F}^H \boldsymbol{\rho} - \boldsymbol{\rho}^H \mathbf{F} \boldsymbol{g} + \boldsymbol{\rho}^H \boldsymbol{\rho}
\end{aligned}
\end{equation}
By expanding the quadratic term, we have \begin{equation}
 \boldsymbol{g}^H \mathbf{F}^H \boldsymbol{\rho} + \boldsymbol{\rho}^H \mathbf{F} \boldsymbol{g} = 2 \operatorname{Re}\{\boldsymbol{g}^H \mathbf{F}^H \boldsymbol{\rho}\}.
\end{equation}
Since $\boldsymbol{\rho}^H \boldsymbol{\rho}$ is a constant independent of $\boldsymbol{g}$, it can be omitted. Therefore, the objective function is equivalently written as
\begin{equation}
\begin{aligned}
\min_{\boldsymbol{g}}\quad\boldsymbol{g}^H \mathbf{F}^H \mathbf{F} \boldsymbol{g} - 2 \operatorname{Re}\{\boldsymbol{g}^H \mathbf{F}^H \boldsymbol{\rho}\}
\end{aligned}
\end{equation}
Noting that $\boldsymbol{g} \in \mathbb{R}^K$, we have:
\begin{equation}
\begin{aligned}
\boldsymbol{g}^H \mathbf{F}^H \mathbf{F} \boldsymbol{g} = \boldsymbol{g}^T \operatorname{Re}\{\mathbf{F}^H \mathbf{F}\} \boldsymbol{g}
\end{aligned}
\end{equation}
\begin{equation}
\begin{aligned}
\operatorname{Re}\{\boldsymbol{g}^H \mathbf{F}^H \boldsymbol{\rho}\} = \boldsymbol{g}^T \operatorname{Re}\{\mathbf{F}^H \boldsymbol{\rho}\}
\end{aligned}
\end{equation}
Accordingly, (10) can be simplified as:
\begin{equation}
\begin{aligned}
\min_{\boldsymbol{g}}\quad \boldsymbol{g}^T \mathbf{Q}_1 \boldsymbol{g} - 2 \mathbf{Q}_2^T \boldsymbol{g}
\end{aligned}
\end{equation}
where 
\begin{equation}
\mathbf{Q}_1 = \operatorname{Re}\{\mathbf{F}^H \mathbf{F}\} = \mathbf{F}_r^T \mathbf{F}_r + \mathbf{F}_i^T \mathbf{F}_i
\end{equation}
\begin{equation}
\mathbf{Q}_2 = \operatorname{Re}\{\mathbf{F}^H \boldsymbol{\rho}\} = \mathbf{F}_r^T \boldsymbol{\rho}_r + \mathbf{F}_i^T \boldsymbol{\rho}_i.
\end{equation}
$\mathbf{F}_r$ and $\boldsymbol{\rho}_r$ are the real parts of $\mathbf{F}$ and $\boldsymbol{\rho}$ respectively. $\mathbf{F}_i$ and $\boldsymbol{\rho}_i$ are the imaginary parts of $\mathbf{F}$ and $\boldsymbol{\rho}$. (13) can be further expressed as a standard QP form:
\begin{equation}
\begin{aligned}
\min_{\boldsymbol{g}}& \quad \frac{1}{2} \boldsymbol{g}^T \mathbf{\hat{Q}} \boldsymbol{g} + \mathbf{\tilde{Q}}^T \boldsymbol{g}\\
& \text{s.t.}  \quad 1^T\boldsymbol{g}=1,\\
& \quad\quad g_k\geq0.
\end{aligned}
\end{equation}
with $\mathbf{\hat{Q}} = 2 \mathbf{{Q}}_1$ and $\mathbf{\tilde{Q}} = -2 \mathbf{Q}_2$. By reformulating (7) into (16), the computational overhead associated with generic convex solvers is eliminated, as the problem is expressed explicitly without repeated parsing or canonicalization \cite{amos2017optnet}. This structured representation allows the direct application of QP solvers without the need for hyperparameter setting \cite{amos2017optnet}, resulting in significant computational gains, particularly in batch or repeated optimization settings. \textcolor{black}{In our implementation, we employed a primal–dual interior-point method to solve the QP problem, with a convergence tolerance of \(10^{-10}\) and a maximum of 5000 iterations.} Furthermore, as demonstrated in \cite{amos2017optnet}, such parametric QP optimization can be embedded into the training objective, where gradients are obtained efficiently via implicit differentiation of the Karush–Kuhn–Tucker (KKT) conditions. This enables the solution mapping to be seamlessly integrated into end-to-end learning architectures. \textcolor{black}{Since ${\rm{\bf{F}}(\boldsymbol\xi)}$ is determined by the predicted probe layout, the QP-optimal power vector also depends on the probe layout. Implicit differentiation of the KKT conditions allows this dependence to be accounted for during backpropagation, as detailed in the following section.}

\textcolor{black}{Note that the quadratic matrix \(\hat{\mathbf Q}\) can be written as \(\hat{\mathbf Q}=2\mathbf R^T\mathbf R\), where \(\mathbf R=[\mathbf F_r^T,\mathbf F_i^T]^T\). Therefore, \(\hat{\mathbf Q}\) is a Gram matrix and is always positive semidefinite (PSD). It further becomes symmetric positive definite (SPD) when \(\mathbf R\) has full column rank. Although the probe response vectors may be highly similar when the corresponding probe locations are close to each other, they can still remain linearly independent. In such cases, the minimum singular value of \(\mathbf R\) may become small but remain nonzero, indicating that \(\mathbf R\) retains full column rank. When \(\hat{\mathbf Q}\) is SPD, the quadratic objective is strictly convex, ensuring a unique global optimum over the convex feasible set \cite{vandenberghe2004convex}. Therefore, no explicit regularization term was added to the QP objective or to the quadratic matrix $\mathbf{\hat{Q}}$ in our method. Regarding the potential ill-conditioning of the quadratic matrix caused by highly correlated probe response vectors $\boldsymbol{a}_k$, the numerical sensitivity of the QP solution is also mitigated in our formulation. Specifically, the probe powers are constrained by $ g_k\geq0$ and $1^T\boldsymbol{g}=1$, which restrict the feasible solution space and can reduce the sensitivity of the solution to numerical perturbations \cite{aster2005parameter}.}

\begin{figure}[t]
\includegraphics[height=3.2cm]{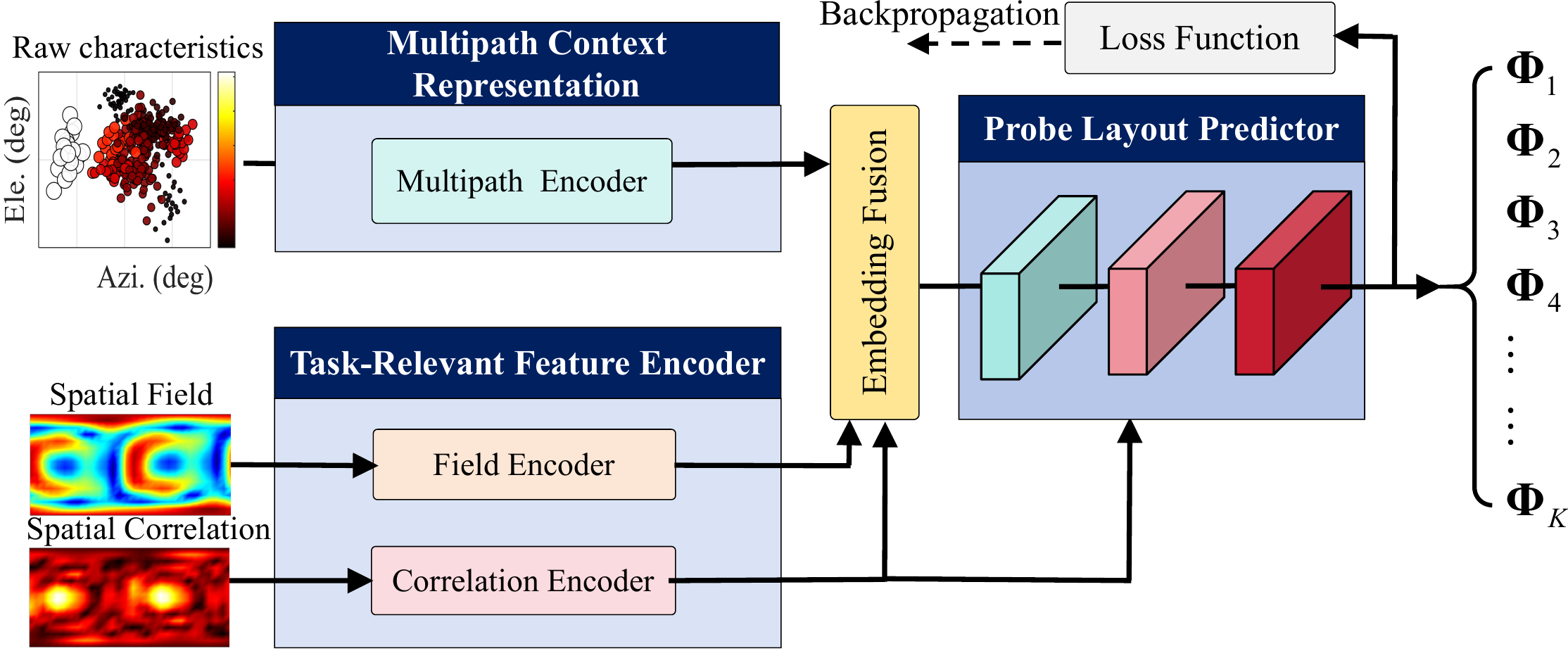}
\centering
\setlength{\abovecaptionskip}{-0.0cm}   
\caption{The architecture of the proposed probe optimization network.
}
\label{whole norwk}
\end{figure}

\section{Proposed Probe Location Optimization Network}
In this section, we propose a novel data-model dual-driven probe location optimization network. To fully exploit the physical characteristics of the wireless channel, the network processes multi-domain DTC for AI model training. In this work, the DTC does not merely refer to a statistical abstraction of the wireless channel, but to a multi-domain digital representation that jointly models the propagation environment and the physical emulation process for downstream OTA optimization tasks. Specifically, the proposed DTC incorporates raw multipath propagation parameters, spatial field responses, and spatial correlation characteristics to capture both intrinsic propagation topology and electrical-size-dependent channel behaviors. Furthermore, a differentiable QP module is integrated to explicitly account for hardware-constrained MPAC emulation mechanisms, including probe deployment and power weighting constraints. Such a propagation-aware and hardware-aware representation enables the AI framework to bridge physical channel understanding and practical OTA emulation optimization.

As illustrated in Fig. \ref{whole norwk}, the proposed architecture consists of two parallel encoding branches followed by a probe layout prediction head. First, task-independent channel spatial information is exploited to obtain the multipath context, which effectively captures the underlying physical propagation patterns and significantly enhances the network performance. Concurrently, a task-relevant feature encoder processes hierarchical channel representations, i.e., (3) and (5). Its output is subsequently fused with the multipath context and fed into the prediction head to determine the optimal probe layout. Note that the  task-relevant term in this paper specifically refers to the dependence of the emulated channel on the electrical size of the test zone. Different electrical sizes give rise to distinct spatial correlation and spatial field responses, thereby necessitating different optimal probe layouts. In contrast, raw multipath features are independent of the electrical size of the test zone and do not capture such task-dependent variations; they are thus referred to as task-independent features.

\begin{figure}[t]
\includegraphics[height=4.2cm]{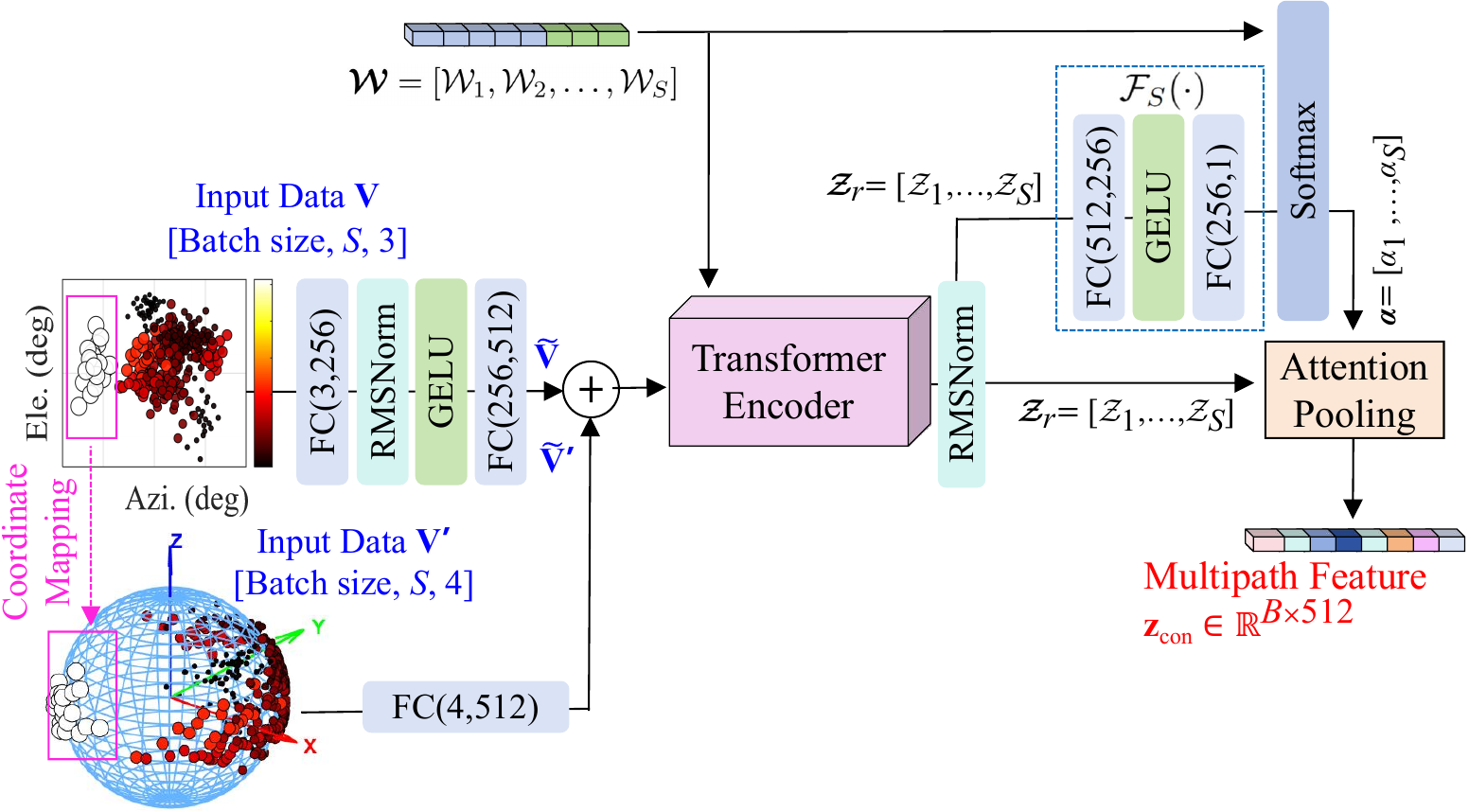}
\centering
\setlength{\abovecaptionskip}{-0.0cm}   
\caption{The architecture of the proposed multipath encoder.
}
\label{multipath_encoder}
\end{figure}

\subsection{Multipath Context Feature}

It was demonstrated that the optimal probe layout highly depends on the raw multipath spatial features\cite{ji2018channel}\cite{kyosti2018radiated}. Reference \cite{kyosti2018radiated} proposed a SAM method to determine the probe layout, relying on the underlying propagation physics rather than numerical optimization. Motivated by this, we design a multipath encoder to capture propagation-aware multipath context, thereby improving network performance. Fig.~\ref{multipath_encoder} illustrates the architecture of the multipath encoder. The input consists of raw multipath propagation data, represented as $\mathbf{V} \in \mathbb{R}^{B \times S \times 3}$, where $B$ denotes the batch size and $S$ is the number of propagation paths. Each path is characterized by three physical parameters: azimuth angle $\phi_i$, elevation angle $\theta_i$, and received power $p_i$. Accordingly, the feature vector of the $i$-th path is defined as $\boldsymbol{v}_i = [\phi_i, \theta_i, p_i]^T$. Since the number of paths varies across channel realizations, zero-padding is applied to obtain a fixed-size representation. A corresponding validity mask vector $\boldsymbol{\mathcal{W}} = [\mathcal{W}_1, \mathcal{W}_2, \ldots, \mathcal{W}_S]$ is constructed to distinguish real paths from padded entries, ensuring that invalid components do not participate in subsequent processing. $\mathcal{W}_i \in \{0,1\}$ indicates whether the $i$-th path is valid. The input features $\mathbf{V}$ are first projected into a high-dimensional space via a learnable embedding module, obtaining $\widetilde{\mathbf{V}}$. 

To enhance geometric consistency with physical propagation, the angular parameters (azimuth and elevation) are transformed into three-dimensional unit direction vectors. Combined with the power, a virtual source propagation vector $\mathbf{v}_i'$ can be constructed as:
\begin{equation}
\mathbf{v}_i'=
\begin{bmatrix}
\cos\theta_i \cos\phi_i \\
\cos\theta_i \sin\phi_i \\
\sin\theta_i \\
p_i
\end{bmatrix},
\end{equation}
Stacking all path-wise vectors yields a new representation $\mathbf{V}' = [\mathbf{v}_1', \mathbf{v}_2', \ldots, \mathbf{v}_S'] \in \mathbb{R}^{B \times S \times 4}$. It is further projected to obtain $\widetilde{\mathbf{V}}'$ and added to $\widetilde{\mathbf{V}}$. The resulting feature vectors, which preserve the geometric structure of propagation and provide complementary spatial features, are fed together with the validity mask $\mathcal{W}$ into a Transformer encoder to model inter-path dependencies \cite{vaswani2017attention}, yielding encoded features $\boldsymbol{\mathcal{Z}}_{r} = [\mathcal{Z}_{1}, \ldots, \mathcal{Z}_{S}]$ for the $S$ paths. The encoder consists of three layers with $8$ attention heads. Self-attention enables global interaction among all paths, capturing spatial dependencies. The padding mask $\mathcal{W}$ is incorporated to prevent invalid paths from contributing, and their outputs are further suppressed after encoding. To obtain a compact representation, a global attention pooling module is employed to adaptively weight and aggregate path features:
\begin{equation}
\mathbf{z}_{\text{con}} = \sum_{i=1}^{S} \alpha_i \mathcal{Z}_{i}, 
\end{equation}
where $\alpha_i$ is the attention weight of the $i$-th path given by:
\begin{equation}
\alpha_i =
\frac{\exp(\tilde{s}_i)}
{\displaystyle\sum_{j=1}^{S}\exp(\tilde{s}_j)},
\end{equation}
with:
\begin{equation}
s_i = \mathcal{F}_S(\mathcal{Z}_i),
\end{equation}
\begin{equation}
\tilde{s}_i =
\begin{cases}
s_i, & \mathcal{W}_i = 1,\\
-\infty, & \mathcal{W}_i = 0.
\end{cases}
\end{equation}
$\mathcal{F}_S(\cdot)$ denotes a learnable scoring function. The resulting representation $\mathbf{z}_{\text{con}} \in \mathbb{R}^{B \times 512}$, referred to as the multipath context feature, captures both the interactions and coupling relationships among multipath components, providing a compact and physics-aware representation for subsequent modeling.

\subsection{Task-Relevant Feature Encoder}

\begin{figure}[t] 
	\centering  
	\vspace{-0.1cm} 
	\setlength{\abovecaptionskip}{-0.1cm}   
	\subfigure[\hspace{-3.5mm}]{
		\includegraphics[width=4.2cm]{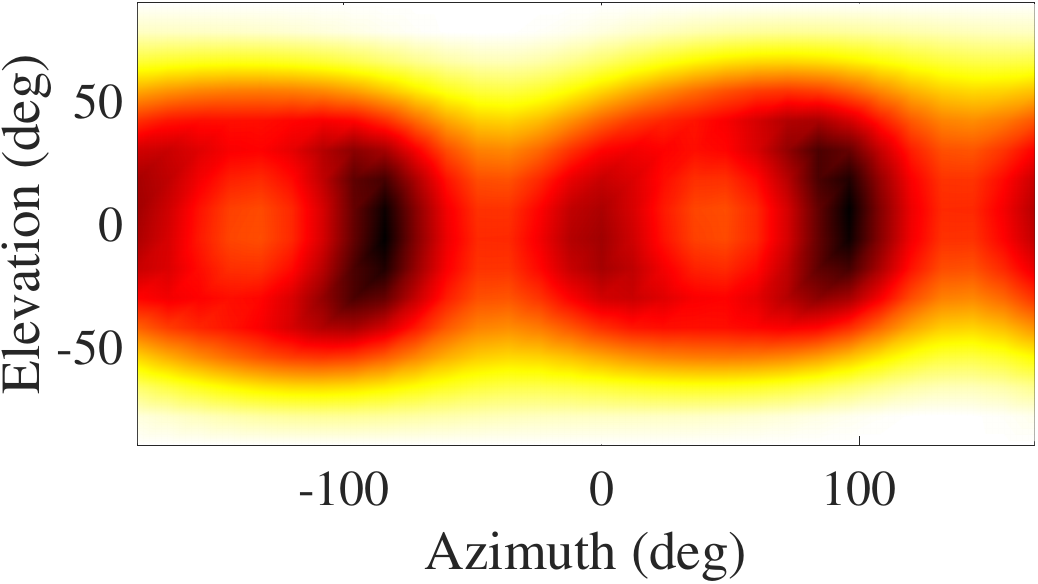}}
	\subfigure[\hspace{-3.5mm}]{
		\includegraphics[width=4.2cm]{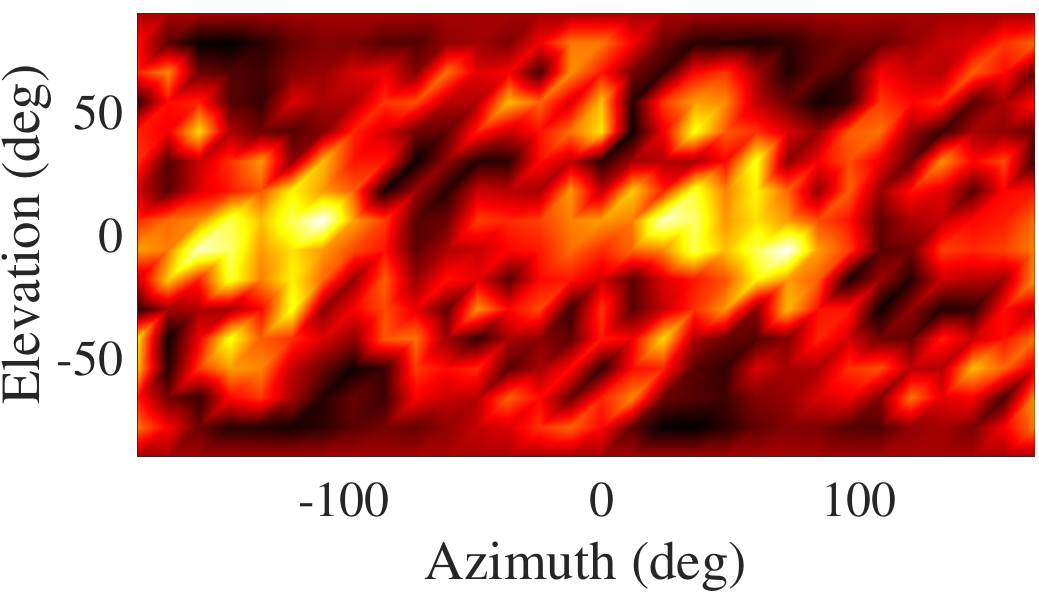}}
	\caption{\textcolor{black}{The spatial correlation over the test zone at (a) $0.6$ GHz and (b) $5$ GHz, respectively.}}
      \label{SPC_two frer}
\end{figure}

 With a given channel realization, Fig. \ref{SPC_two frer} illustrates the spatial correlation at $0.6$ GHz and $5$ GHz for a test zone with $d = 20  cm$. The horizontal and vertical axes correspond to the azimuth and elevation angles associated with different virtual antenna pairs, i.e.,  ${\boldsymbol{r}}_{u_1,l}^{{Rx}}-\boldsymbol{r}_{u_2,l}^{{Rx}}$, where $\mathcal{M} = 30$ and $\mathcal{N} = 16$ sampling points are uniformly determined over the azimuth and elevation domains, respectively, yielding a total of $L = 480$ virtual antenna pairs.  It demonstrates significant electrical size (testing frequency)-dependent differences. Thus, to obtain an optimal probe layout, the electrical
size of the test zone should be incorporated into a task-oriented learning framework.

\begin{figure}[t]
\includegraphics[height=6.8cm]{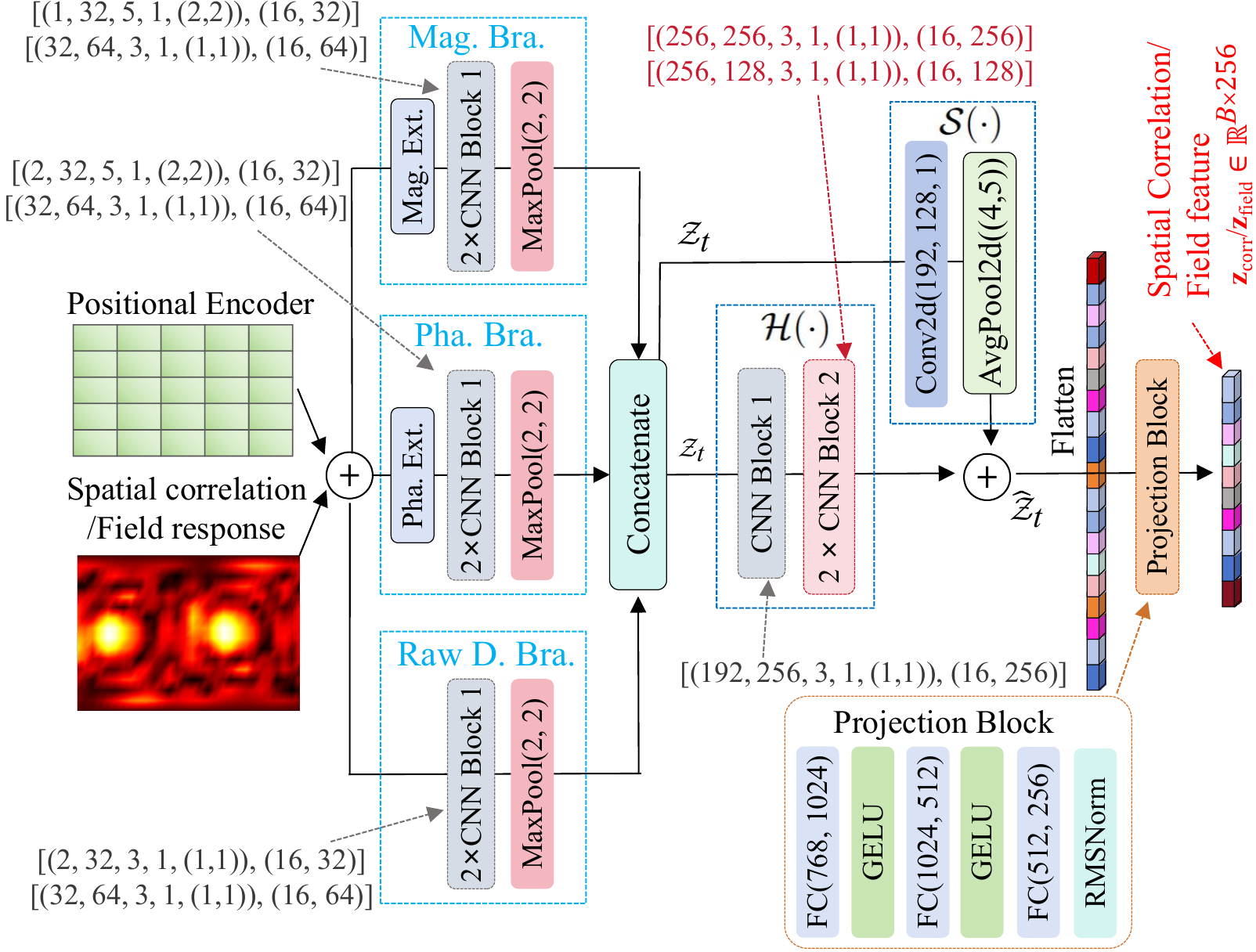}
\centering
\setlength{\abovecaptionskip}{-0.0cm}   
\caption{The network structures of the complex feature encoder, where Mag. Ext. and Pha. Ext. denote the magnitude and phase extraction operators, respectively.}
\label{complex_encoder}
\end{figure}

\begin{figure}[t] 
	\centering  
	\vspace{-0.1cm} 
	\setlength{\abovecaptionskip}{-0.1cm}   
	\subfigure[\hspace{-3.5mm}]{
		\includegraphics[width=3.9cm]{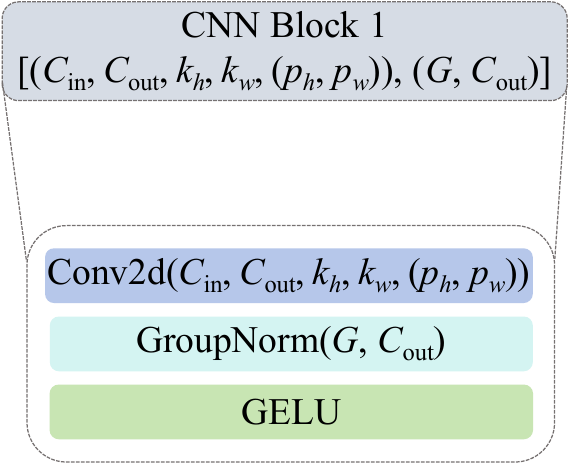}}
	\subfigure[\hspace{-3.5mm}]{
		\includegraphics[width=3.9cm]{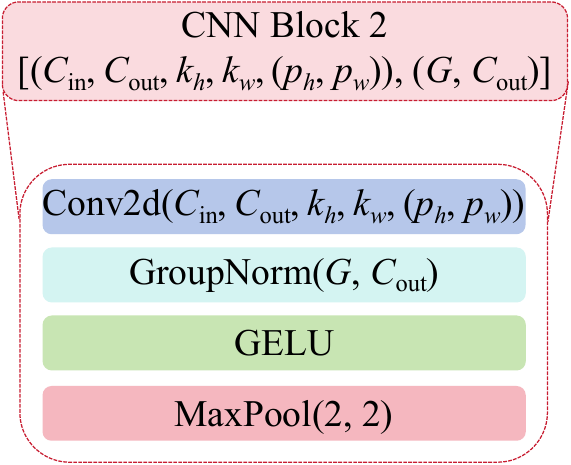}}
	\caption{\textcolor{black}{Illustration of two CNN Blocks: (a) Block 1 and (b) Block 2.}}
      \label{Covblock}
\end{figure}
\subsubsection{Spatial Correlation/Field Encoder}

Fig. \ref{complex_encoder} presents the complex-valued processors for the spatial correlation and field encoders. To address angular periodicity, a trigonometric encoding $[\sin(\phi'), \cos(\phi'), \sin(\theta'), \cos(\theta')]$ is first constructed and mapped into a learnable embedding, which is then added to the input features as a residual positional bias. The obtained feature is represented by $\mathbf{X} \in \mathbb{R}^{B\times2\times\mathcal{N}\times\mathcal{M}}$, corresponding to the complex spatial correlation and field data, where the two channels correspond to the real and imaginary components, respectively. $\mathbf{X}$ inherently couples amplitude variations with phase evolution. Directly processing $\mathbf{X}$ using real-valued networks may disrupt this structure. To address this issue, a structured representation is adopted to explicitly separate and subsequently recombine these physical components. Let $\mathbf{X}_c = \mathbf{X}_{real}+j\mathbf{X}_{imag}$, where $\mathbf{X}_{real}$ and $\mathbf{X}_{imag}$ are the two channels of $\mathbf{X}$. Then, the complex-valued feature can be decomposed into three complementary forms: $\mathbf{X}_{{mag}} = |\mathbf{X}_c|,\quad\mathbf{X}_{{pha}} = [\cos(\angle \mathbf{X}_c),\ \sin(\angle \mathbf{X}_c)],\quad\mathbf{X}_{{raw}} = \mathbf{X}$. Here, $\mathbf{X}_{{mag}}$ reflects the data magnitude, $\mathbf{X}_{{pha}}$ captures phase variations, and $\mathbf{X}_{{raw}}$ preserves the original complex structure together with amplitude–phase coupling. This decomposition facilitates structured representation learning and thereby improves the modeling of complex-valued dependencies. Each component is processed through dedicated convolutional branches to extract corresponding features. The employed convolutional neural network (CNN) 1 and 2 are illustrated in Fig.~\ref{Covblock}, where the parameters are marked. The resulting features are concatenated as $\mathcal{Z}_{t}$ and further transformed via convolutional layers with progressive spatial downsampling, forming a nonlinear transformation $\mathcal{H}(\cdot)$. To facilitate gradient propagation and stabilize optimization, a shortcut mapping $\mathcal{S}(\cdot)$ is introduced \cite{he2016deep}, leading to
\begin{equation}
\hat{\mathcal{Z}}_{t} = \mathcal{H}(\mathcal{Z}_{t}) + \mathcal{S}(\mathcal{Z}_{t}).
\end{equation}
The refined features $\hat{\mathcal{Z}}_{t}$ are flattened and projected into $\mathbf{z}_{\mathrm{corr}}\in \mathbb{R}^{B\times256}$ or $\mathbf{z}_{\mathrm{field}}\in \mathbb{R}^{B\times256}$, respectively, yielding a compact representation of spatial correlation and field responses.

\begin{figure}[t]
\includegraphics[height=5.3cm]{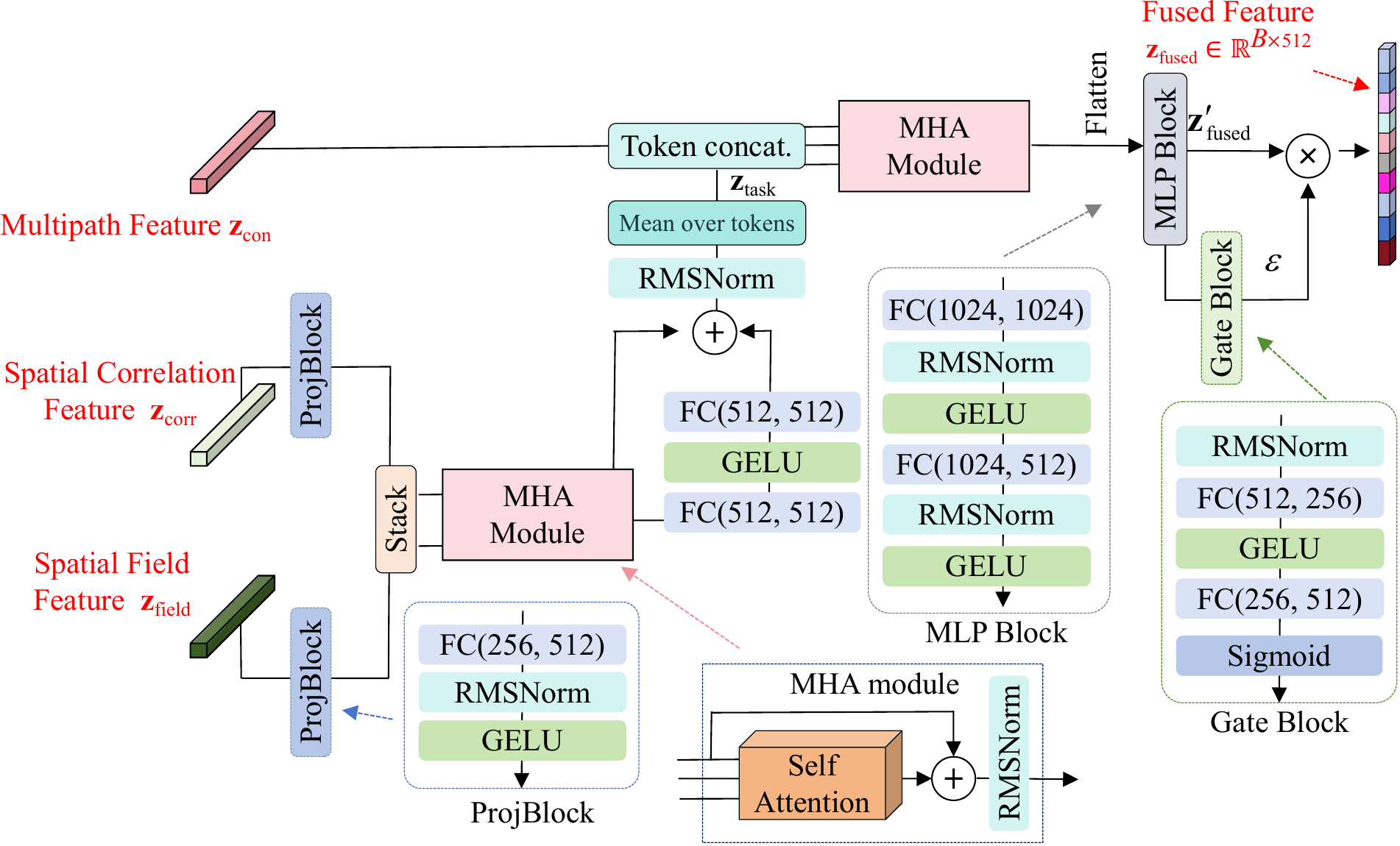}
\centering
\setlength{\abovecaptionskip}{-0.0cm}   
\caption{The structures of the feature fusion network.}
\label{fusion}
\end{figure}

\begin{figure}[t]
\includegraphics[height=5.6cm]{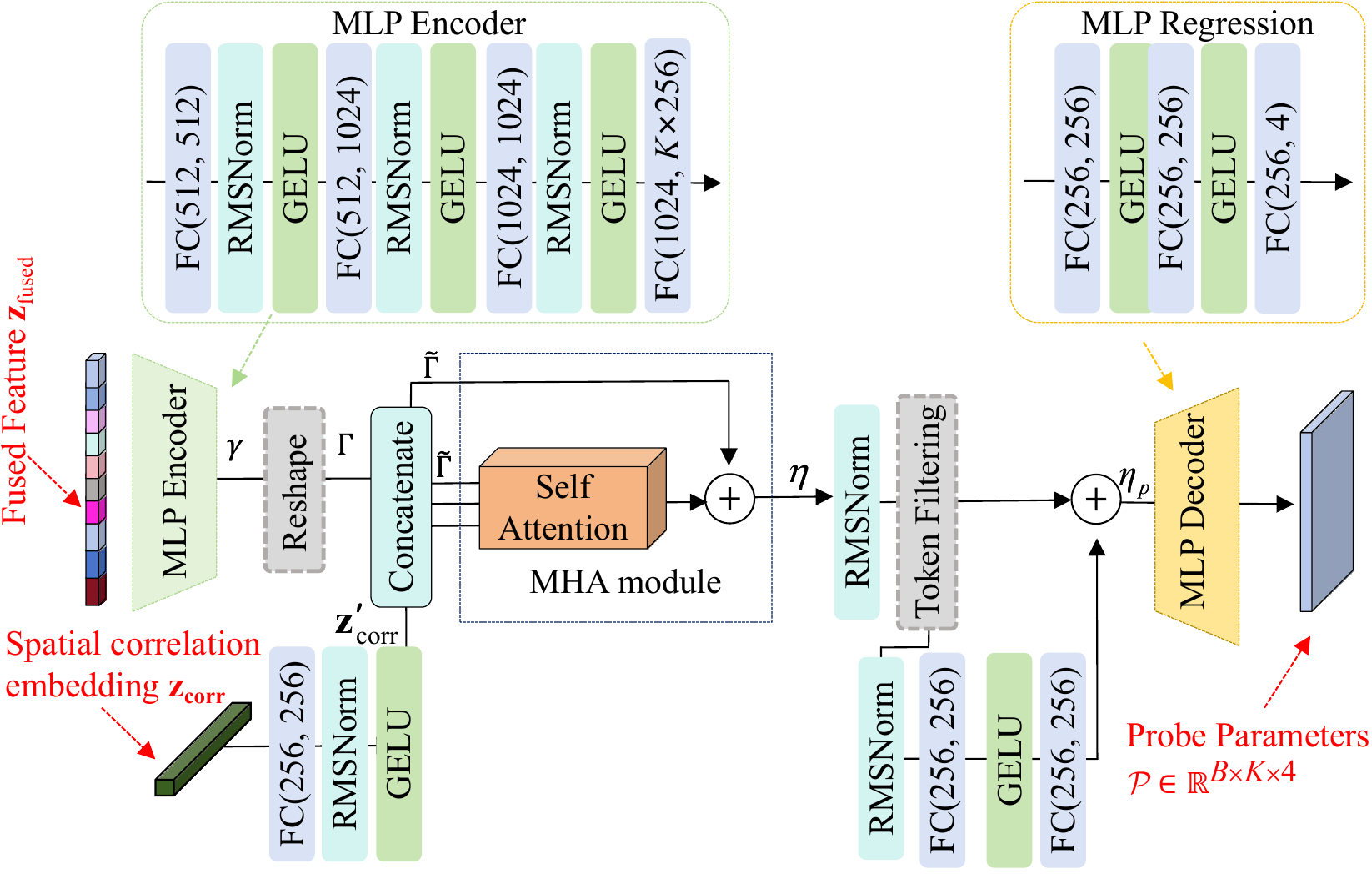}
\centering
\setlength{\abovecaptionskip}{-0.0cm}   
\caption{The structures of the probe layout generation network.}
\label{probe deduction}
\end{figure}

\subsection{Feature Fusion}
With the obtained multipath context feature and task-relevant feature, a fusion network is designed as illustrated in Fig. \ref{fusion}. Specifically, the two task-relevant spatial correlation and spatial field features are first processed independently through projection blocks. Then, they are concatenated along the token dimension and processed by a multi-head self-attention (MHA) module with $8$ heads, as defined in Fig. \ref{fusion}, to model the interactions between these two tokens. The resulting representations are further refined by a feed-forward network (FFN) module with a residual connection \cite{vaswani2017attention}. We then average the two normalized tokens to obtain $\mathbf{z}_{\mathrm{task}}\in \mathbb{R}^{B\times512}$. Then, in a second step (top part of Fig.~\ref{fusion}), the multipath features $\mathbf{z}_{\text{con}}$ are concatenated with $\mathbf{z}_{\mathrm{task}}$ along the token dimension, followed by an $8$ head MHA module. This supplies task-relevant features with contextual multipath cues. The output is flattened and projected with an multi-layer perceptron (MLP) block as shown in Fig. \ref{fusion}, resulting in $\mathbf{z}'_{\mathrm{fused}}\in \mathbb{R}^{B\times512}$. Finally, a gate block produces channel wise weights $\varepsilon\in \mathbb{R}^{B\times512}$, and the fused feature is obtained as:
\begin{equation}
\mathbf{z}_{\mathrm{fused}} = \mathbf{z}'_{\mathrm{fused}} \odot \varepsilon,
\end{equation}
where $\odot$ is the Hadamard product. This operation refines each channel independently, helping suppress less reliable responses while preserving useful information.
\subsection{Target-Aware Probe Layout Generation}
Given the fused features $\mathbf{z}_{\mathrm{fused}}\in \mathbb{R}^{B\times512}$, which capture both multipath context and task-relevant channel characteristics, our goal is to generate $K$ probe positions in the angular domain. Since the optimization of one probe location affects the residual fitting space available to other probes, probe deployment is intrinsically a coupled set prediction problem rather than independent coordinate regression. Thus, we model the task as a joint prediction problem of multiple probes, where a set of $K$ probe tokens is learned and refined through interaction. This enables the model to capture dependencies among probes while conditioning on the target-related information. Specifically, as shown in Fig. \ref{probe deduction}, the fused feature $\mathbf{z}_{\mathrm{fused}}$ is first projected into a high-dimensional representation through an MLP encoder, obtaining $\mathbf{\gamma} \in \mathbb{R}^{B \times (256\cdot K)}$, which is then reshaped into a set of $K$ probe tokens:
\begin{equation}
\mathbf{\Gamma} = \text{Reshape}(\mathbf{\gamma}) \in \mathbb{R}^{B\times K \times 256}.
\end{equation}
Each token corresponds to a candidate probe in the latent embedding space, forming a set representation of the probe configuration. To jointly model inter-probe dependencies while incorporating task-specific information, the spatial correlation embedding $\mathbf{z}_{\mathrm{corr}}$ is projected to $\mathbf{z}'_{\mathrm{corr}}$ and appended as the $(K+1)$-th token:
\begin{equation}
\tilde{\mathbf{\Gamma}} = [\mathbf{\Gamma}; \mathbf{z}'_{\mathrm{corr}}],
\end{equation}
An $8$-head MHA module is then applied over all $K+1$ tokens, resulting in ${\mathbf{\eta}}$. This attention-based relational modeling allows each probe to interact with other probes while being conditioned on the spatial correlation characteristics. After the attention operation, the target token is removed, and the remaining probe tokens are further refined by an FFN, yielding the refined probe tokens $\mathbf{\eta}_p \in \mathbb{R}^{B\times K \times 256}$, which are then mapped to angular parameters through an MLP regression head, yielding a probe location set ${\mathbf{\mathcal{P}}} \in \mathbb{R}^{B\times K \times 4}$,
where the $k$-th probe is parameterized as $(\hat{s}_{\phi,k}, \hat{c}_{\phi,k}, \hat{s}_{\theta,k}, \hat{c}_{\theta,k})$. To ensure geometric consistency and avoid discontinuities in angle representation, the azimuth and elevation location angles of the $k$-th probe are recovered via:
\begin{equation}
\phi_{p,k} = \mathrm{atan2}(\hat{s}_{\phi,k}, \hat{c}_{\phi,k}), \quad
\theta_{p,k} = \mathrm{atan2}(\hat{s}_{\theta,k}, \hat{c}_{\theta,k}).
\label{eq27}
\end{equation}
This formulation enforces angular periodicity, producing a set of probe locations parameterized by azimuth and elevation angles $ {\Phi}_k = (\phi_{p,k},\theta_{p,k})$.

\subsection{Loss Function}
In this subsection, a loss function balancing the maximum and mean emulation deviations is designed. Specifically, with the generated probe layout $[\mathbf{\Phi}_1,...,\mathbf{\Phi}_K]$, one can compute the emulated spatial correlation vector $\boldsymbol{\hat{\rho}} = {\rm{\bf{F}}}\cdot\boldsymbol{{g}}$ as discussed in Section ${\rm{\uppercase\expandafter{\romannumeral3}}}$. The differentiable QP module is embedded to obtain the probe weights with (16), which enables negligible computational overhead and efficient large-scale training. As the probe power weights from (16) aim to minimize the mean emulation deviation, we design the loss function as:
\begin{equation}
    \mathcal{L} = \underbrace{\mathcal{L_{\text{s-}\infty}}+\mu_q \mathcal{L}_{\text{q}}}_{\mathcal{L}_d}+\mu_e \mathcal{L}_{\text{e}},
    \label{netloss}
\end{equation}
emphasizing the minimization of the maximum deviation and the upper tail of the deviation distribution. $\mu_q = 0.3$ and $\mu_e = 0.01$ are hyperparameters.   The maximum emulation deviation can be expressed by $\| \boldsymbol{\hat{\rho}} - \boldsymbol{{\rho}} \|_\infty$, where $\| \cdot||_\infty$ denotes the infinity norm. However, since it is non-differentiable, we adopt a smooth approximation based on the log-sum-exp operator \cite{nesterov2005smooth}. To this end, define the element-wise emulation deviation as $e_i = |\rho_i-\hat{\rho}_i|$, where $i=1,..., L$ indexes the entries of the spatial correlation vector. Let $\mathcal{I}_\zeta$ denote the index set corresponding to the largest $\zeta$ deviations among $|e_i|$, where $\zeta = \max(1, \lfloor 0.01\cdot L \rfloor)$ is adopted here. The smooth infinity norm can be computed as:
\begin{equation}
\mathcal{L}_{\text{s-}\infty} = 
\frac{1}{B} \sum_{b=1}^{B}
\left[
\kappa \log \sum_{i \in \mathcal{I}_\zeta}
\exp\left(\frac{|e_i|}{\kappa}\right)
\right],
\end{equation}
$\kappa = 0.06$ is a hyperparameter, a smaller value of which yields a better approximation to the infinity norm but may lead to less stable optimization. To further optimize the large emulation deviation, a quantile loss term is defined:
\begin{equation}
\mathcal{L}_{\text{q}}=
\frac{1}{B} \sum_{b=1}^{B} q_b, 
\end{equation}
where $q_b$ denotes the $95$th percentile of the emulation deviations for the $b$-th sample. It characterizes the top $5\%$ region of emulation deviations for each sample, accounting for the high-deviation region. On the other hand, as the obtained elevation angle of the $k$-th probe $\theta_{p,k}$ from (\ref{eq27}) lies in $[-\pi,\pi]$, we introduce a soft penalty term:
\begin{equation}
\mathcal{L}_{\text{e}}=
\frac{1}{BK}
\sum_{b=1}^{B}
\sum_{k=1}^{K}
\max\left( \frac{180}{\pi}|\theta_{p,k}| - 90, 0 \right)^2.
\end{equation}
which can enforce $\theta_{p,k}$ being within $[-\pi/2,\pi/2]$. Overall, the proposed loss function effectively reduces large emulation deviations and complements the probe weighting strategy, which focuses on the mean emulation deviation.

\textcolor{black}{The emulation loss evaluating the deviations between the emulated and target spatial correlation, i.e., $\mathcal{L}_d$ in (\ref{netloss}), depends jointly on ${\rm{\bf{F}}(\boldsymbol\xi)}$ and the corresponding QP-optimal power vector $\boldsymbol{g}$. When the probe layout changes, ${\rm{\bf{F}}(\boldsymbol\xi)}$ changes accordingly, while the optimal power vector $\boldsymbol{g}$ obtained from the QP also changes because it is determined from the updated ${\rm{\bf{F}}(\boldsymbol\xi)}$. Hence, the effect of a probe-layout variation on the outer loss contains both contributions of probe layout and corresponding power weights. Conceptually, the gradient of $\mathcal{L}_d$ can be written as:
\begin{equation}
    \frac{\partial\mathcal L_d}{\partial\boldsymbol\xi}=\underbrace{
\frac{\partial\mathcal L_d}{\partial\mathbf F}
\frac{\partial\mathbf F}{\partial\boldsymbol\xi}
}_{\text{I}}
+
\underbrace{
\frac{\partial\mathcal L_d}{\partial\boldsymbol{g}}
\frac{\partial\boldsymbol{g}}{\partial\mathbf F}
\frac{\partial\mathbf F}{\partial\boldsymbol\xi}
}_{\text{II}}.
\label{eq31}
\end{equation}
The first term accounts for the direct effect of the change in the probe layout (also the associated ${\rm{\bf{F}}(\boldsymbol\xi)}$), whereas the second term accounts for the change in the QP-optimal power allocation induced by the changed ${\rm{\bf{F}}(\boldsymbol\xi)}$, which also affects the emulation loss. In other words, unlike a conventional end-to-end network in which the loss can be evaluated directly from the network output, the final loss in our framework depends not only on the predicted probe layout, but also on the optimal probe power allocation associated with that layout. Therefore, the dependence of this additional optimization variable on the network output should also be accounted for during backpropagation. If the QP solution is detached during backpropagation, the contribution of the second term in equation (\ref{eq31}) is removed, and the optimal power vector is locally treated as fixed when updating the probe layout. The dependence of the optimal probe power vector on ${\rm{\bf{F}}(\boldsymbol\xi)}$ is ignored in the backward pass. However, in the actual process, a changed probe layout produces a different ${\rm{\bf{F}}(\boldsymbol\xi)}$ and consequently requires a different QP optimal power allocation. }

\subsection{Discussion}
Compared to conventional methods, the proposed data–model dual-driven network achieves improved probe layout optimization performance by jointly leveraging spatial correlation characteristics, raw multipath features, and field responses. Specifically, spatial correlation defines the target characteristic to be fitted, while raw multipath features and field responses provide propagation-aware physical information. Their joint modeling enables the network to incorporate both task-oriented fitting and propagation-model guidance. Furthermore, the proposed framework is applicable to diverse channel scenarios and varying $K$, which will be demonstrated in the following section. For $K = 16$, the total number of trainable parameters is $2.68\times10^7$, dominated by the Multipath Context Feature module and the Probe Layout Generation module. It is worth noting that, unlike AI-radio access network (AI-RAN) systems where computation, memory, and energy consumption are critical constraints\cite{zhang2025way}\cite{ma2025deep}\cite{ma2026energy}\cite{ma2025hybrid}, the proposed method is designed for laboratory-based OTA testing with sufficient resources, focusing on accurate channel emulation.

\textcolor{black}{In this work, the role of DTC lies primarily in providing a structured and physically meaningful digital representation of the target propagation channel to support its physical reconstruction. The digital representation not only serves as input to the AI network but also defines the target spatial characteristics for physical channel emulation. Through the differentiable QP module and the emulation error-based loss function, the digital channel representation is directly connected to the physical emulation model and its optimization objective, rather than serving only as the source of simulated training data. It should be noted that the present work focuses on the digital-to-physical reconstruction process and does not involve real-time interaction between the digital and physical domains.  Such interaction is left for future extension toward a fully closed-loop DTC system.}

\begin{table}[t]
\centering
\caption{Angle Offsets for the 20 Paths}
\label{tab:offset_angles}
\begin{tabular}{|c|c||c|c|}
\hline
Path index $m$ & Angle Offset $\delta_m$ & Path index $m$ & Angle Offset $\delta_m$ \\
\hline
1, 2   & $\pm 0.0447^\circ$ & 11, 12 & $\pm 0.6797^\circ$ \\
\hline
3, 4   & $\pm 0.1413^\circ$ & 13, 14 & $\pm 0.8844^\circ$ \\
\hline
5, 6   & $\pm 0.2492^\circ$ & 15, 16 & $\pm 1.1481^\circ$ \\
\hline
7, 8   & $\pm 0.3715^\circ$ & 17, 18 & $\pm 1.5195^\circ$ \\
\hline
9, 10  & $\pm 0.5129^\circ$ & 19, 20 & $\pm 2.1551^\circ$ \\
\hline
\end{tabular}
\label{offset}
\end{table}

\begin{table}[t]
\centering
\small
\setlength{\tabcolsep}{4pt}
\caption{Defined Testing Frequency Points}
\label{tab:freq_points}
\begin{tabular}{|c|c|c|c|c|c|c|c|c|}
\hline
\textbf{Index} & 1 & \cellcolor{gray!20}2$^{*}$ & 3 & 4 & 5 & 6 & 7 & 8 \\
\hline
\textbf{Freq (GHz)} & 0.6 & \cellcolor{gray!20}0.7 & 0.85 & 0.9 & 1.4 & 1.5 & 1.6 & 1.7 \\
\hline\hline
\textbf{Index} & \cellcolor{gray!20}9$^{*}$ & 10 & 11 & \cellcolor{gray!20}12$^{*}$ & 13 & 14 & 15 & \cellcolor{gray!20}16$^{*}$ \\
\hline
\textbf{Freq (GHz)} & \cellcolor{gray!20}1.8 & 1.9 & 2.0 & \cellcolor{gray!20}2.1 & 2.2 & 2.3 & 2.4 & \cellcolor{gray!20}2.565 \\
\hline\hline
\textbf{Index} & 17 & 18 & \cellcolor{gray!20}19$^{*}$ & 20 & 21 & \cellcolor{gray!20}22$^{*}$ & 23 & \cellcolor{gray!20}24$^{*}$ \\
\hline
\textbf{Freq (GHz)} & 2.6 & 3.3 & \cellcolor{gray!20}3.5 & 3.7 & 4.0 & \cellcolor{gray!20}4.2 & 4.4 & \cellcolor{gray!20}4.9 \\
\hline\hline
\textbf{Index} & 25 & 26 & 27 & \cellcolor{gray!20}28$^{*}$ & 29 & 30 & \cellcolor{gray!20}31$^{*}$ & 32 \\
\hline
\textbf{Freq (GHz)} & 5.0 & 5.1 & 5.15 & \cellcolor{gray!20}5.5 & 5.725 & 5.8 & \cellcolor{gray!20}5.9 & 6.0 \\
\hline
\end{tabular}
\label{frequency}
\end{table}

\section{Numerical Analysis}
In this section, the performance of the proposed DTC-based probe location optimization network for the emulation of diverse channels is examined in terms of accuracy and efficiency, compared to the conventional strategies. The network architecture and parameters are shown in Figs. \ref{multipath_encoder}–\ref{probe deduction}. The channel simulator, namely the Beijing University of Posts and Telecommunications Channel Model Generator-IMT2030 (BUPT-CMG-IMT2030), is used to generate the channel multipath parameters \cite{zhang2023channel}. First, $N$ clusters are generated, each characterized by a cluster power $P_n$, a mean azimuth AoA ${\varphi}_{n, mean}^{AoA,azi}$, and a mean elevation AoA ${\varphi}_{n, mean}^{AoA,ele}$, where $N$ randomly varies from $5$ to $19$. Then, for the $n$-th cluster, $M = 20$ paths are generated with equal power and assigned angle offsets relative to the mean azimuth and elevation AoAs. Specifically, the azimuth or elevation AoA of the $m$-th path in the $n$-th cluster is given by ${\varphi}_{n,m}^{AoA,azi/ele}=\delta_{m}\cdot\sigma_{n}^{azi/ele}+{\varphi}_{n, mean}^{AoA,azi/ele}$, where $\delta_m$ denotes the angle offset of the $m$-th path, as specified in Table \ref{offset}. $\sigma^{azi/ele}_{n}$ is the azimuth or elevation angle spread of the $n$-th cluster. Unlike standard channel models that assign the same angle spread to all clusters, we randomly generate $N$ angle spreads for the $N$ clusters to enhance the data diversity. $\sigma^{azi}_{n}$ and $\sigma^{ele}_{n}$ are within $[5^\circ, 22^\circ]$ and $[2^\circ, 12^\circ]$, respectively. To break the symmetry in Table \ref{offset}, the azimuth and elevation AoAs are randomly paired. Then, testing-frequency-dependent spatial field response and spatial correlation characteristics are generated. Table \ref{frequency} lists the defined testing frequency points, and the diameter of the test zone $d = 20 cm$. With the given multipath parameters, one frequency point (marked with a star) is randomly selected to generate the spatial field response and spatial correlation. A total of 90000 channel realizations are generated. The dataset is split into training and validation sets with an 8:1 ratio, and the network is trained for 200 epochs with batch size of 64, with $K = 16$ probe locations to be predicted unless otherwise specified. The network parameters corresponding to the minimum validation loss are retained for evaluation. The AdamW optimizer is employed with a learning rate of $3\times10^{-5}$ and a weight decay of $10^{-5}$, with gradient clipping at global norm 1.0. The learning rate follows a 5-epoch linear warmup and then decays to $10^{-6}$ using cosine annealing; stochastic weight averaging is applied over the final $30\%$ of training.

\begin{figure}[t] 
	\centering  
	\vspace{-0.1cm} 
	\setlength{\abovecaptionskip}{-0.1cm}   
	\subfigure[\hspace{-3.5mm}]{
		\includegraphics[width=4.2cm]{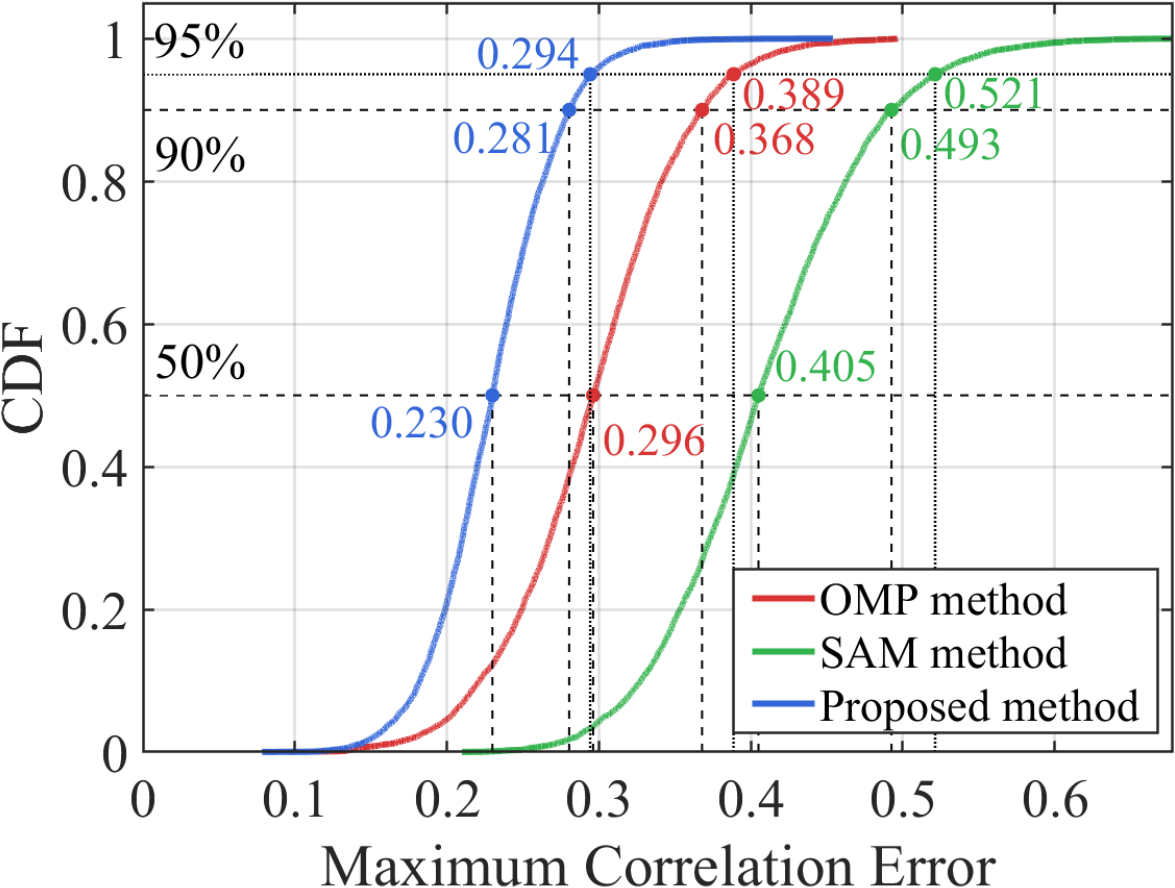}}
	\subfigure[\hspace{-3.5mm}]{
		\includegraphics[width=4.2cm]{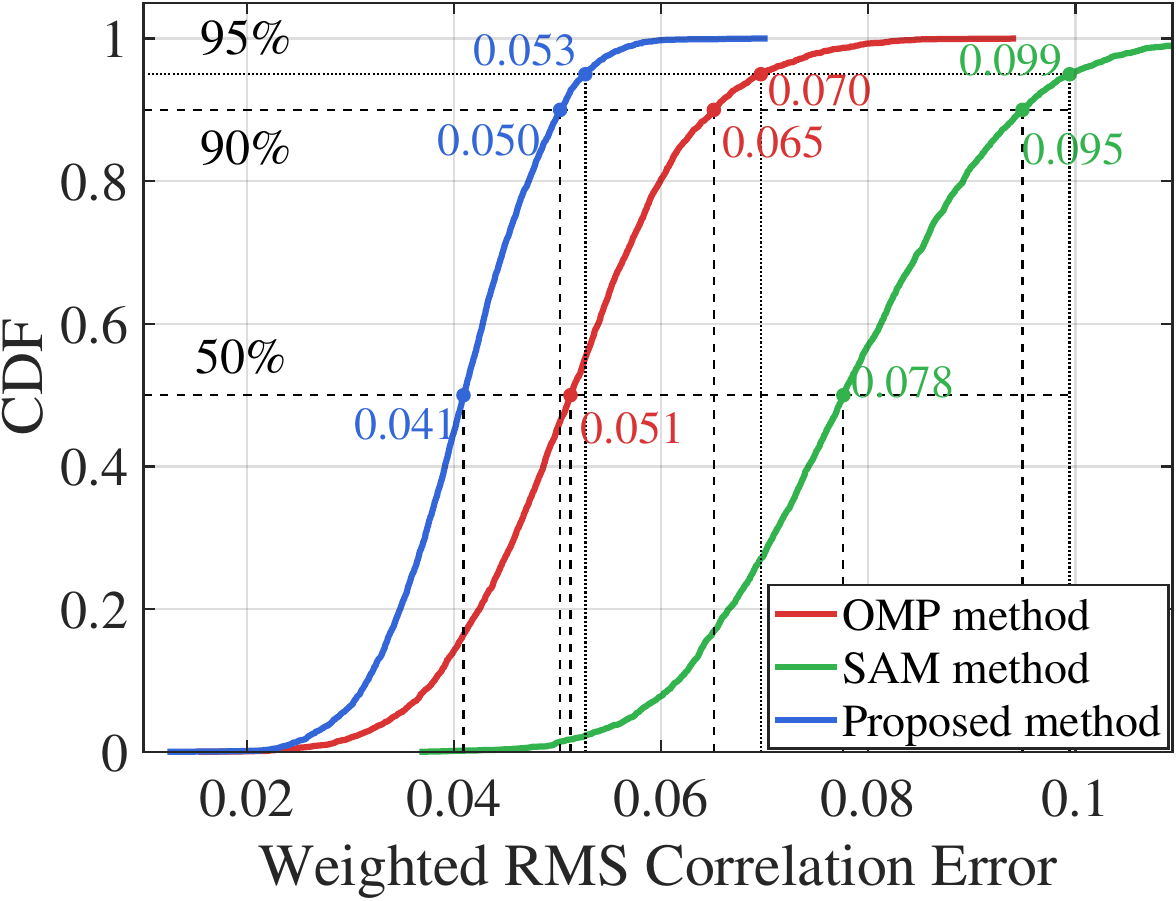}}
	\caption{\textcolor{black}{Cumulative distribution functions of the (a) maximum correlation error and (b) WRMS error achieved by the OMP, SAM, and proposed methods.}}
      \label{OMP_com}
\end{figure}

\begin{figure}[t]
\includegraphics[height=4.6cm]{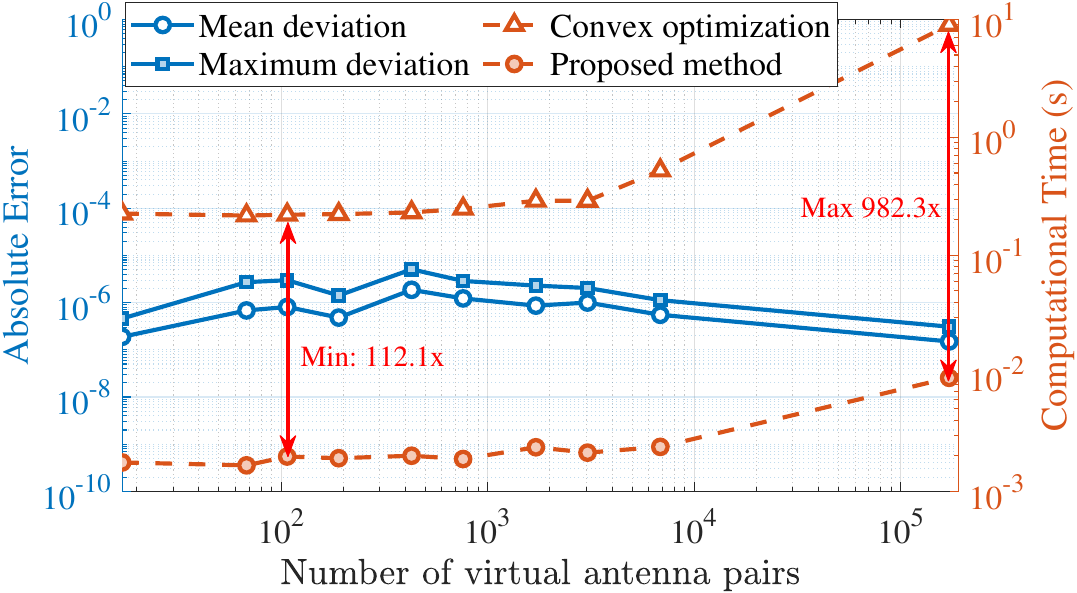}
\centering
\setlength{\abovecaptionskip}{-0.0cm}   
\caption{The comparisons between the convex optimization and the proposed method.}
\label{cvxcompare}
\end{figure}

\subsection{Performance Comparison}

In this section, the OMP algorithm with convex optimization, a typical sequential selection strategy, is adopted as a baseline for evaluating the performance of the predicted probe locations. Since it performs discrete location selection, a dense grid of candidate probe locations is predefined with a step size of $1^\circ$. \textcolor{black}{Furthermore, we employed the spatial angle mapping (SAM) method \cite{kyosti2018radiated} that determines the probe layout based on the target channel PAS, as an additional representative method for comparison. The probe power weights are obtained with convex optimization as well. All experiments were conducted on the same workstation equipped with an Intel Core i9-13900HX CPU, an NVIDIA GeForce RTX 4060 Laptop GPU, and 32 GB RAM.} As achieving high-fidelity channel emulation becomes more challenging at higher testing frequencies, the proposed method is compared with the baseline algorithms at $5.9$ GHz. Fig. \ref{OMP_com} presents the cumulative distribution functions of the maximum and weighted-root-mean-square (WRMS) spatial correlation emulation errors \cite{kyosti2018radiated} achieved by the baseline and the proposed methods over 5000 channel realizations. The results show that the proposed method outperforms the baseline algorithms in both error metrics, demonstrating its effectiveness.

\textcolor{black}{On the other hand, the emulation of 5000 channels using the proposed method is completed within a few seconds, whereas the OMP and SAM methods require several hours and tens of minutes, respectively.} The significantly reduced complexity results from not only the fast inference capability of the AI model but also the proposed probe weighting method. To comprehensively evaluate the applicability of the proposed probe weighting method, its accuracy and computational time are compared with the widely used convex optimization method under varying dimensions of $\boldsymbol{{\rho}}$, i.e., the number of virtual antennas. Fig. \ref{cvxcompare} presents the element-wise deviations between the power vectors obtained via convex optimization, $\boldsymbol{g}^{C} \in \mathbb{R}^{K \times 1}$, and the proposed QP-based weighting method, $\boldsymbol{g}^{Q} \in \mathbb{R}^{K \times 1}$, along with the corresponding computational time. The mean and maximum deviations are defined as $\frac{1}{K}\sum_{k=1}^{K} |g^{Q}_k - g^{C}_k|$ and $\max\limits_{k}{|g^{Q}_k - g^{C}_k|}$, respectively. The results show that, under different conditions, the deviations between the two methods remain below $10^{-5}$, which are negligible in practice, indicating identical results. In contrast, the proposed method achieves a speedup of $112.1$ times to $982.3$ times over the convex optimization approach, demonstrating the efficiency of the proposed method.

\begin{figure}[t] 
	\centering  
	\vspace{-0.1cm} 
	\setlength{\abovecaptionskip}{-0.1cm}   
	\subfigure[\hspace{-3.5mm}]{
		\includegraphics[width=7.8cm]{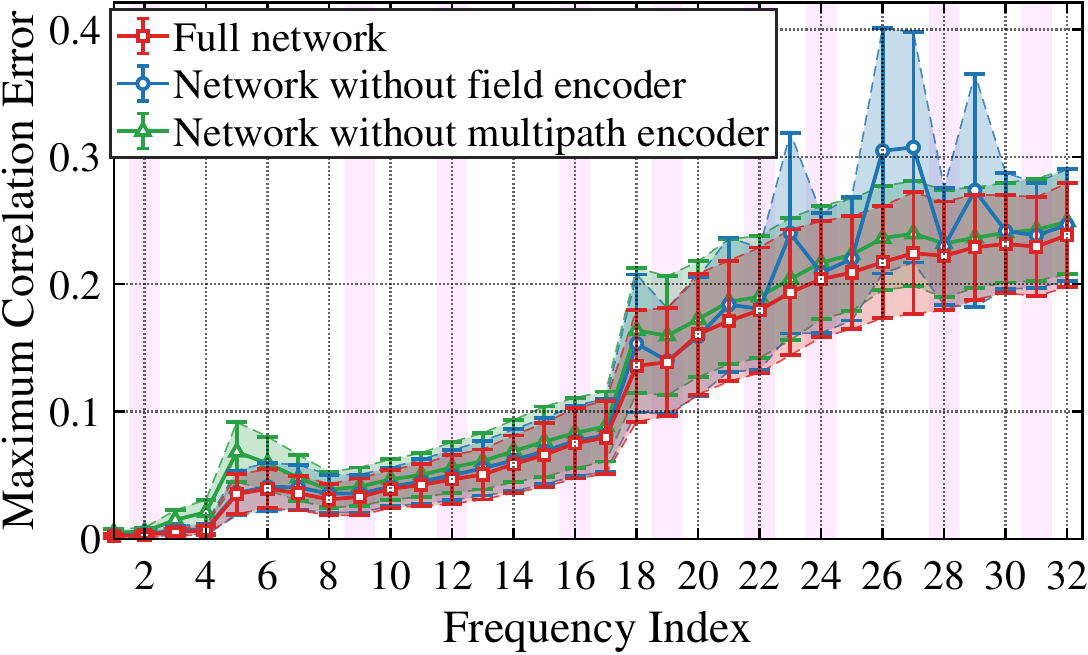}}
        	\setlength{\abovecaptionskip}{-0.1cm}   
	\subfigure[\hspace{-3.5mm}]{
		\includegraphics[width=7.8cm]{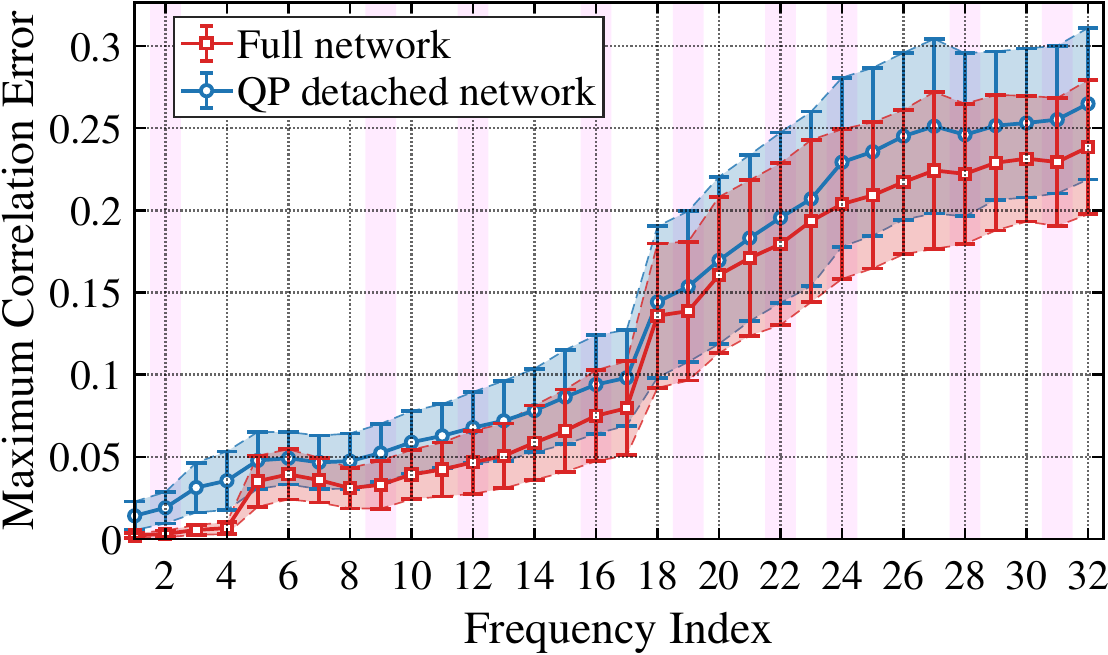}}
	\subfigure[\hspace{-3.5mm}]{
		\includegraphics[width=7.8cm]{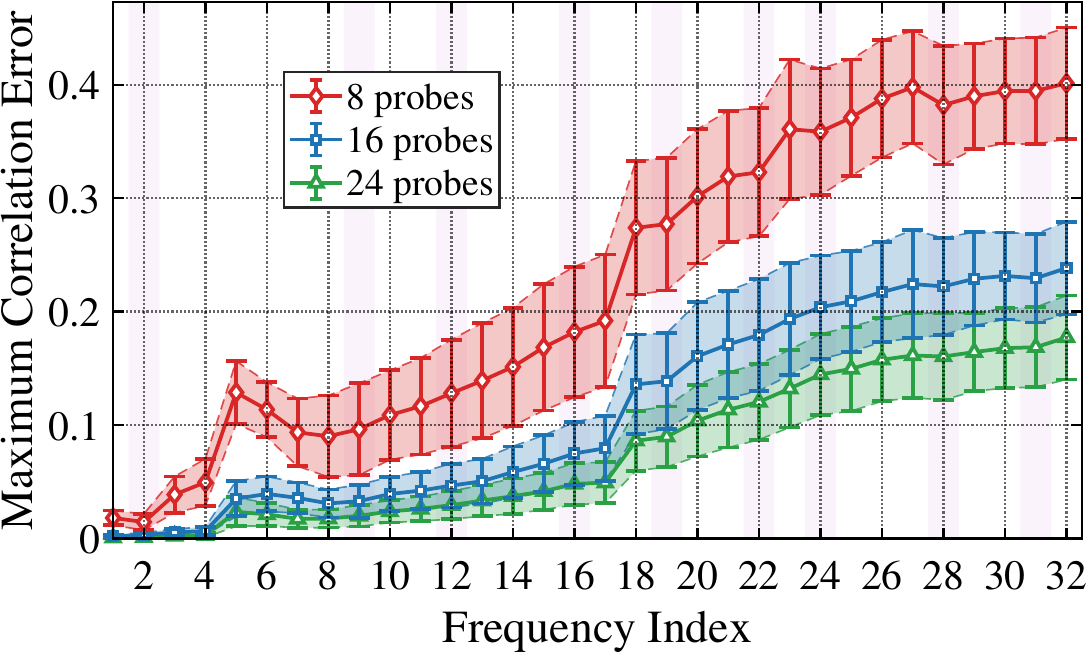}}
	\caption{\textcolor{black}{Statistics of the maximum correlation errors at different frequency points for (a) different network architectures, (b) the full network and its detached-QP variant, and (c) different numbers of probes \(K\). The pink regions indicate the training frequency points.}}
      \label{Gene}
\end{figure}

\subsection{Ablation and Generalizability Study}
In the proposed AI architecture, in addition to the target spatial correlation, raw multipath spatial features and the spatial field response are incorporated to help the network capture the underlying propagation patterns and improve generalization performance. In this subsection, an ablation study is conducted to evaluate the contributions of these two modules. Specifically, we remove the multipath encoder and the field encoder in Fig. \ref{whole norwk}, respectively, and modify the interface of the fusion module accordingly. \textcolor{black}{Furthermore, we conducted a detached-QP ablation. In this variant, the same QP is solved in the forward pass, while the gradient through the QP solution is stopped during backpropagation. Therefore, the comparison isolates the contribution of differentiating through the QP layer.} The resulting networks are then retrained with the same dataset and configuration. Subsequently, for each frequency point in Table \ref{frequency}, 500 channel realizations are generated to assess generalization across frequency points unseen during training.

Fig. \ref{Gene} (a) presents the mean and standard deviation of the maximum spatial correlation emulation error across various frequency points for different network variants. The pink regions denote the training frequency points. The results show that the full network achieves high emulation accuracy and strong robustness, whereas the performance of the ablated variants degrades significantly. Additionally, the full network exhibits strong generalization performance at unseen frequency points. The performance curve varies smoothly with increasing frequency and follows the expected physical trend, as higher frequencies correspond to a larger electrical size of the test area, leading to increased emulation difficulty. This observation further confirms the physical consistency of the proposed method. \textcolor{black}{In contrast, the network without the multipath encoder exhibits larger emulation errors, particularly at low frequencies. This can be attributed to the complementary roles of multipath context and task-oriented features. At low frequencies, the electrical size of the test zone is small, and only limited spatial variation can be resolved from the field and correlation responses. Therefore, the raw multipath parameters retain the angular and power characteristics of the propagation paths and provide complementary information, explaining the pronounced performance degradation when the multipath encoder is removed.
On the other hand, the spatial field response plays a different role. As the frequency increases, the electrical size becomes larger, and the spatial field exhibits more detailed variations over the test region. Although spatial correlation captures the resulting second-order characteristics, part of the detailed field information is not explicitly retained. Therefore, the spatial field response provides a finer description of the frequency-dependent spatial variation. As shown in Fig. \ref{Gene} (a), removing the field encoder has a relatively small effect at low frequencies but leads to larger deviations at unseen high-frequency points. In contrast, the full network exhibits smoother performance variations across frequencies, indicating that the complementary field and correlation representations contribute to cross-frequency generalization. This study demonstrates that incorporating multipath features and spatial field responses is critical for achieving both accuracy and generalization. Furthermore, Fig. \ref{Gene} (b) presents the mean and standard deviation of the maximum spatial correlation emulation error across different frequency points for the full network and its detached-QP variant. The results show that the full network achieves lower emulation errors than the detached-QP variant, demonstrating the contribution of differentiating through the QP layer to probe layout optimization.}

Fig. \ref{Gene} (c) presents the performance of the proposed network under different numbers of probes $K$. Consistent with propagation laws \cite{ji2018channel}, the emulation accuracy improves with increasing $K$, demonstrating the applicability of the proposed method to different probe configurations. Moreover, increasing the number of probes improves not only reconstruction accuracy but also generalization to unseen frequency points, as the curves become smoother as $K$ increases. Unlike conventional data-driven models, where increasing model degrees of freedom often exacerbates overfitting \cite{goodfellow2016deep}, the additional probes introduced in the proposed framework provide structured degrees of freedom that better capture the underlying propagation mechanisms.

\begin{figure}[t]
\includegraphics[height=6.6cm]{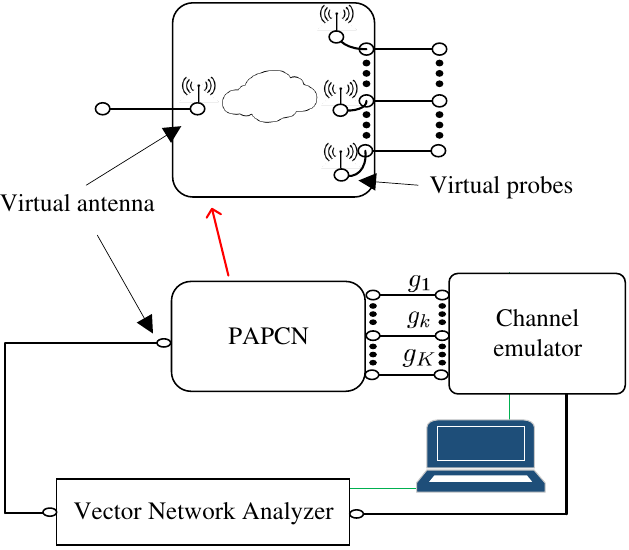}
\centering
\setlength{\abovecaptionskip}{-0.0cm}   
\caption{System diagram of measurement setup.}
\label{schematic}
\end{figure}

\begin{figure}[t]
\includegraphics[height=4.6cm]{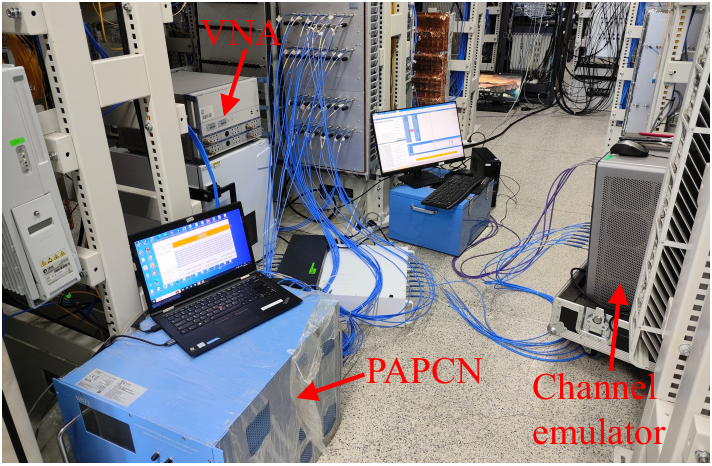}
\centering
\setlength{\abovecaptionskip}{-0.0cm}   
\caption{Actual photograph of the measurement setup.}
\label{Actual}
\end{figure}

\begin{figure}[t]
\includegraphics[height=6.6cm]{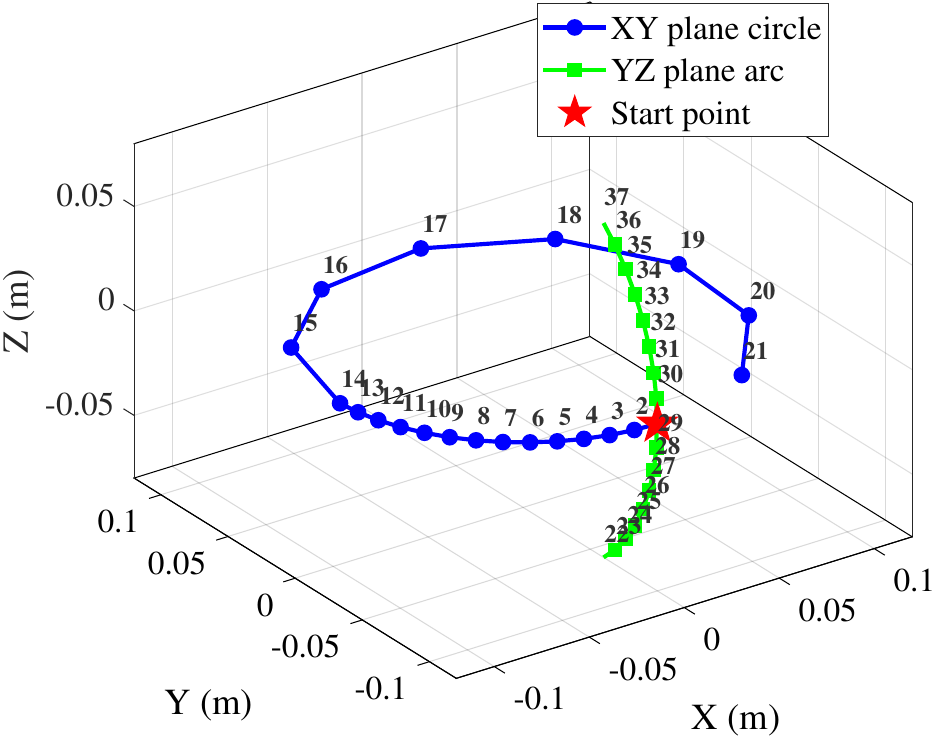}
\centering
\setlength{\abovecaptionskip}{-0.0cm}   
\caption{An illustration of the virtual antenna layout.}
\label{virtual antenna layout}
\end{figure}

\section{Experimental Validation}

 This section presents preliminary measurements to experimentally validate the effectiveness of the proposed method in 3D propagation channel emulation. 
 \subsection{Measurement Setup}

\textcolor{black}{To validate the effectiveness of the optimized probe layout at the hardware level, a PAPCN-based virtual MPAC setup is employed.} A schematic of the measurement system is shown in Fig. \ref{schematic}, consisting of:

\begin{itemize}
  \item 
A vector network analyzer (VNA) measuring signal response.
\end{itemize}

\begin{itemize}
  \item 
A CE with $64$ interfaces.
\end{itemize}

\begin{itemize}
  \item 
A $64\times16$ PAPCN.
\end{itemize}

\begin{itemize}
  \item 
A laptop controlling the CE and communicating with the VNA to save the measurement data.
\end{itemize}

\textcolor{black}{As detailed in \cite{wang2022efficient}\cite{kyosti2020fading}\cite{reed2018massive}, the PAPCN-based setup can emulate the propagation responses corresponding to arbitrary probe locations through programmable phase control, and is therefore referred to as a virtual MPAC. Specifically, the phases of the signal paths between each input and output port are adjusted to emulate the expected virtual probe responses corresponding to predefined spatial directions. Unlike a physical MPAC, which reconstructs the target spatial channel in a truly radiated manner, the PAPCN emulates the corresponding propagation responses in a conductive manner. Therefore, the PAPCN is employed in this work to validate the effectiveness of the optimized probe layout at the hardware level in a cost-effective manner, rather than serving as a fully equivalent replacement for a physical MPAC. Fig. \ref{Actual} shows a photograph of the measurement setup.}

 \subsection{Measurement Campaign}

In our measurement setup, the testing signals at $2.565$ GHz are generated by the VNA and fed into the channel emulator. The processed signals are then fed into the PAPCN with predefined power weights. By adjusting the phase of the signal path between the $k$-th input of the PAPCN and the output, the $k$-th virtual probe can be emulated. The responses from the $K$ virtual probes are combined at the output of the PAPCN and measured by the VNA. During the measurement, the PAPCN is adjusted to emulate the signal responses of the $u_1$-th and $u_2$-th virtual antennas, denoted as $y_{u_1}$ and $y_{u_2}$, respectively. Note that (6) characterizes the statistical properties of the emulated channel rather than those of a single realization. Therefore, 1000 channel realizations are generated by the channel emulator. Accordingly, the signal response at the $b$-th realization for the $u_1$-th virtual antenna is denoted as $y_{u_1}(b)$. The emulated spatial correlation is given by
\begin{equation}
\hat{\rho}_{u_1, u_2} = \frac{\sum_{b} (y_{u_1}(b) - \bar{y}_{u_1})(y_{u_2}(b) - \bar{y}_{u_2})^*}{\sqrt{\sum_{b} |y_{u_1}(b) - \bar{y}_{u_1}|^2 \cdot \sum_{b} |y_{u_2}(b) - \bar{y}_{u_2}|^2}},
\end{equation}
where $\bar{y}_{u_1}$ and $\bar{y}_{u_2}$ denote the mean values of $y_{u_1}$ and $y_{u_2}$, respectively.

Fig. \ref{virtual antenna layout} illustrates the defined virtual antenna positions, where the red star denotes the reference virtual antenna (indexed as the first antenna). In the azimuth plane, the sampling interval is set to $0.1\lambda$ over the first quarter of the circle and $0.5\lambda$ over the remaining three quarters. The antenna indices increase in the clockwise direction. \textcolor{black}{In the elevation plane, an arc spanning $\pm60^{\circ}$ is sampled with an interval of $0.1\lambda$. A total of $37$ virtual antennas are deployed, and the spatial correlation is measured with respect to the reference virtual antenna. This reduced sampling scheme is used to evaluate how well the reconstructed channel matches the target channel at representative spatial locations. In contrast, the dense spherical sampling method illustrated in Fig. 2 is used for network training, but would require a prohibitively large number of antenna pair measurements in practice. Therefore, the reduced sampling strategy is adopted in the experiment, following the methodology described in 3GPP TR 38.827 \cite{3GPP827}, to balance measurement complexity and accuracy while adequately capturing the main lobe of the spatial correlation function \cite{gao2022over}.}

\begin{figure}[t]
\includegraphics[height=4.6cm]{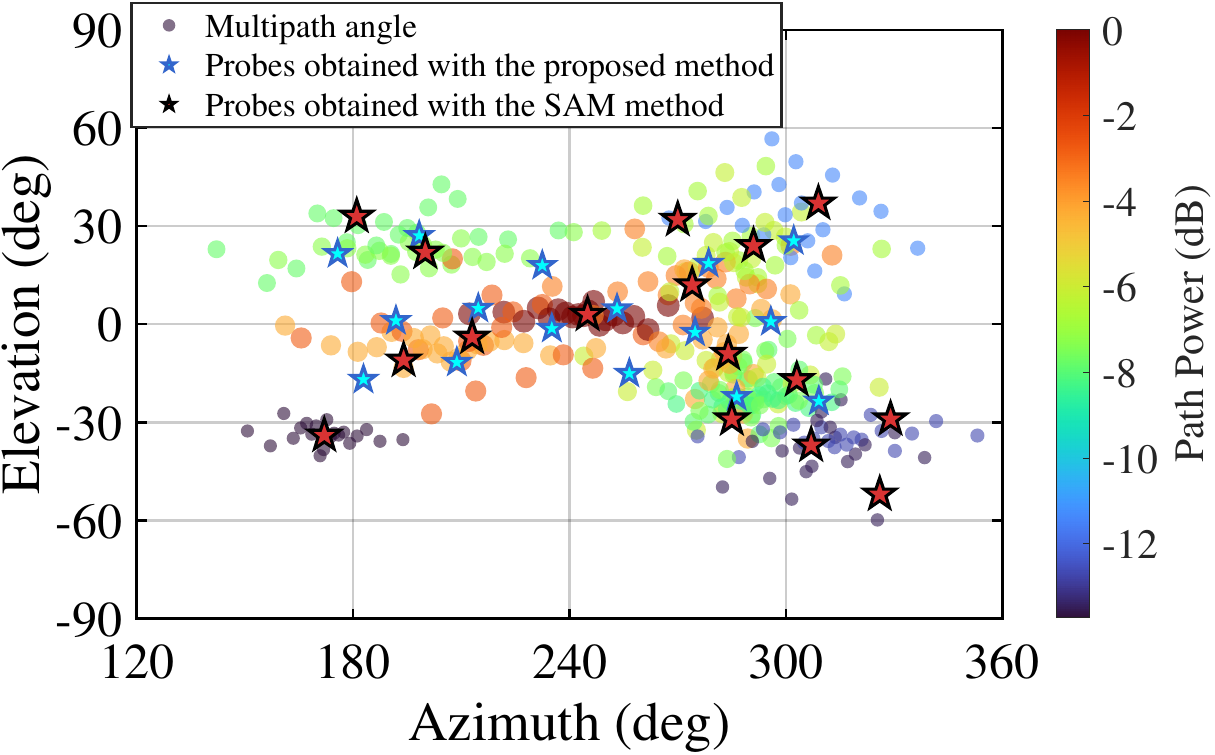}
\centering
\setlength{\abovecaptionskip}{-0.0cm}   
\caption{An illustration of the multipath angles and probe locations.}
\label{multipath probe}
\end{figure}

\begin{figure}[t]
\includegraphics[height=4.6cm]{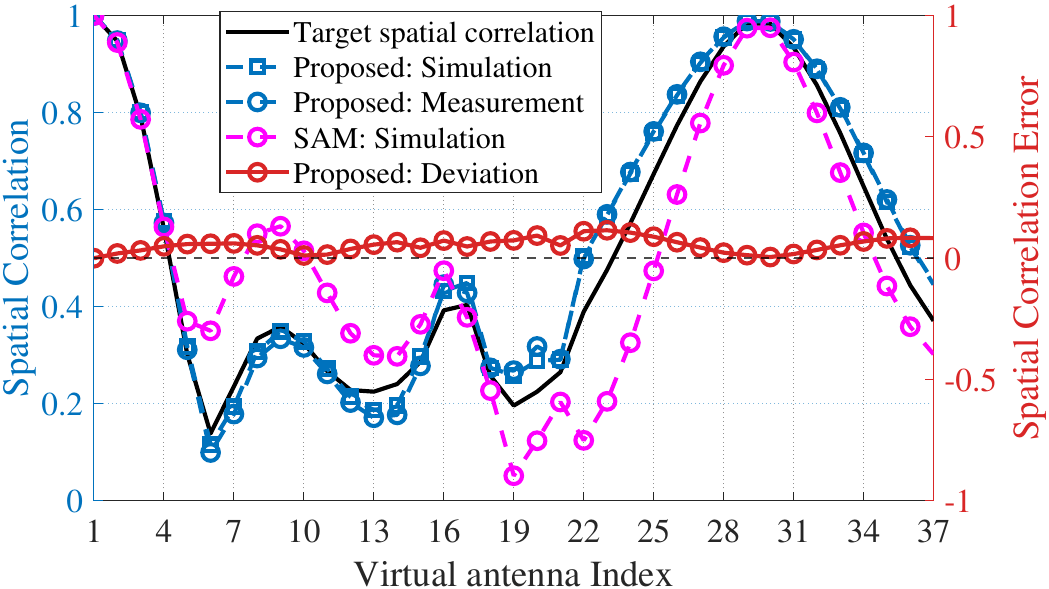}
\centering
\setlength{\abovecaptionskip}{-0.0cm}   
\caption{The measured and simulated spatial correlation of the emulated channel using different methods.}
\label{meaResults}
\end{figure}

 \subsection{Measurement Results}

\textcolor{black}{In this section, a challenging channel with $N=17$ clusters is generated to examine the performance of the proposed network, as shown in Fig. \ref{multipath probe}. The multipath components are widely distributed across the azimuth and elevation domains, which typically requires a large number of probes for high-fidelity emulation. As shown in Fig. 16, the probe locations obtained by the SAM method are mainly concentrated around the centers of the dominant PAS regions, which is consistent with its power-based design principle. In contrast, the probe locations obtained by the proposed method are distributed differently, indicating that the proposed optimization does not merely follow the dominant multipath directions. Fig. \ref{meaResults} presents the measured and simulated spatial correlations obtained using the proposed method, together with the simulated results of the SAM method. The measured results agree well with the simulated ones. The red line represents the deviation of the measured spatial correlation from the target, with a maximum deviation of $0.12$ and a WRMS error of $0.04$, indicating excellent agreement. The largest deviations are observed in the elevation plane, particularly at virtual antenna indices $22–25$. For the SAM method, the maximum deviation and WRMS error reach $0.28$ and $0.13$, respectively. Significant deviations are observed in both the azimuth and elevation planes. Specifically, the SAM method overestimates the target spatial correlation at virtual antenna indices $7–9$ and underestimates it at indices $22–25$. The proposed method substantially reduces these deviations in both regions.}

\section{Conclusion}

In this paper, a novel DTC-based data–model dual-driven probe location optimization framework has been proposed for high-fidelity 3-D channel emulation in MPAC systems. By leveraging multi-domain channel representations, including raw multipath spatial features, spatial correlation, and spatial field responses, the proposed AI architecture effectively captures both the intrinsic propagation characteristics and task-oriented channel features. Furthermore, an efficient QP-based probe weighting strategy is incorporated as a differentiable optimization module, enabling end-to-end training that minimizes the physical emulation error.

Numerical results demonstrate that the proposed method significantly outperforms conventional approaches in both accuracy and efficiency. In particular, the proposed probe weighting method achieves identical accuracy to convex optimization solutions while providing substantial computational acceleration from $112.1$ times to $982.3$ times. More importantly, the proposed network exhibits strong generalization capabilities across unseen frequency points, with smoothly varying performance that aligns with the underlying physical propagation laws. Ablation results confirm that the joint utilization of multipath context and spatial field representations is essential for achieving robust and better performance. The effectiveness of the proposed method is further validated through experimental measurements based on a PAPCN-enabled virtual MPAC setup, where excellent agreement with the target spatial correlation is achieved.

Extending the proposed framework to incorporate measurement-driven feedback from practical MPAC systems, enabling closed-loop interaction between physical environments and their virtual representations, will be considered in future work toward a fully realized digital twin channel framework. \textcolor{black}{In addition, practical deployment of physically reconfigurable MPAC systems requires calibration of probe positioning errors and the relative amplitude and phase responses among different RF chains, while the achievable probe reconfiguration rate is limited by mechanical movement speed. These implementation aspects will also be investigated in future work.}

 \bibliographystyle{IEEEtran}
 
 \bibliography{ref}

\end{document}